\documentclass[twocolumn]{aastex631}
\usepackage{graphicx}
\usepackage{wrapfig}
\usepackage{bm}

\begin{document}
\title{Exploring the precision limits of activity tracer measurements in spectra from the Habitable Zone Planet Finder}

\author[0009-0001-6669-264X]{Roan Arendtsz}
\affiliation{Carleton College, One North College Street, Northfield, MN 55057, USA}

\author[0000-0002-4788-8858]{Ryan C. Terrien}
\affiliation{Carleton College, One North College Street, Northfield, MN 55057, USA}
\email{rterrien@carleton.edu}

\author[0009-0005-5520-1648]{Claire J. Rogers}
\affiliation{Department of Physics \& Astronomy, The University of California, Irvine, Irvine, CA 92697, USA}

\author[0000-0001-9596-7983]{Suvrath Mahadevan}
\affiliation{Department of Astronomy \& Astrophysics, 525 Davey Laboratory, 251 Pollock Road, Penn State, University Park, PA, 16802, USA}
\affiliation{Center for Exoplanets and Habitable Worlds, 525 Davey Laboratory, 251 Pollock Road, Penn State, University Park, PA, 16802, USA} 

\author[0000-0001-8720-5612]{Joe P.\ Ninan}
\affil{Department of Astronomy and Astrophysics, Tata Institute of Fundamental Research, Homi Bhabha Road, Colaba, Mumbai 400005, India}

\author[0000-0003-0149-9678]{Paul Robertson}
\affiliation{Department of Physics \& Astronomy, The University of California, Irvine, Irvine, CA 92697, USA}

\author[0000-0001-9662-3496]{William D. Cochran}
\affil{McDonald Observatory and Department of Astronomy, The University of Texas at Austin, USA}
\affil{Center for Planetary Systems Habitability, The University of Texas at Austin, USA}

\author[0000-0002-2144-0764]{Scott A. Diddams}
\affiliation{Electrical, Computer, and Energy Engineering, University of Colorado Boulder, Boulder, Colorado, USA}
\affiliation{Department of Physics, University of Colorado Boulder, Boulder, Colorado, USA}

\author[0000-0003-1312-9391]{Samuel Halverson}
\affiliation{Jet Propulsion Laboratory, California Institute of Technology, 4800 Oak Grove Drive, Pasadena, California 91109}

\author[0000-0001-8127-5775]{Arpita Roy}
\affiliation{Astrophysics \& Space Institute, Schmidt Sciences, New York, NY 10011, USA}

\author[0000-0002-4046-987X]{Christian Schwab}
\affiliation{School of Mathematical and Physical Sciences, Macquarie University, Sydney, Australia}

\author[0000-0001-7409-5688]{Gudmundur Stefansson}
\affil{Astrophysics \& Space Institute, Schmidt Sciences, New York, NY 10011, USA}
\affiliation{Anton Pannekoek Institute for Astronomy, 904 Science Park, University of Amsterdam, Amsterdam, 1098 XH}

\begin{abstract}

A rigorous understanding of instrumental limitations is necessary to accurately interpret low-level astrophysical signals in spectra obtained with stabilized, high-resolution radial velocity spectrograph systems. In particular, uncontrolled changes of the wavelength-dependent system throughput can introduce systematic variations in line strength measurements that serve as stellar activity tracers. We find evidence of such systematic variation at the 1-2\% level in equivalent width measurements from near-infrared stellar spectra obtained with the Habitable Zone Planet Finder (HPF). We argue that this variation is instrumental, and has a clear detector-dominated component at some times, but is not fully corrected with typical flat correction. We examine a straightforward spectral ratio-based method for correcting this variability using the stellar data itself as a reference. This method improves the precision of equivalent width measurements for 18 strong absorption lines with low levels of telluric contamination, reducing observed short-term ($<1$ hour) scatter from as high as $3.2\times$ the photon noise level to within $1.5\times$, and most lines within $1.1-1.2\times$. 
These improved equivalent width measurements enable the measurement of the rotation periods of the slowly rotating stars GJ 699, Teegarden's Star, Ross 128, and GJ 1093. The measurement for Ross 128 is the first obtained with spectroscopic data, and for GJ 1093 helps resolve a period degeneracy in the literature.
Our results highlight the importance of correcting low-frequency instrumental variation in extracting high-precision spectroscopic measurements.

\end{abstract}

\section{Introduction}

Doppler radial velocity (RV) echelle spectrographs have demonstrated the ability to detect and characterize exoplanets at and at the sub-meter-per-second level, which corresponds to a fractional Doppler precision of a few parts per billion ($1~\mathrm{m}\,\mathrm{s}^{-1} /c \sim 3\times10^{-9}$). Reaching this level of precision requires careful treatment of instrumental systematics \citep[e.g.,][]{yarara_2021}. Excluding stellar magnetic activity and rotation as the origin of these signals also conventionally involves the simultaneous analysis of activity indices \citep[e.g.,][]{lovis_2011, Giguere2016, wise_2018, ning_2019}, equivalent widths (EWs) \citep{thompson_2017, schofer_2019}, cross correlation function shapes \citep{lafarga_2021}, and other spectral parameters \citep[e.g.,][]{zechmeister_2018} obtained from the same RV spectra.

We focus here on the measurement of individual stellar absorption line strengths, as parameterized by the EW. While individual line strength measurements are orders of magnitude less precise than the RV measurements based on many hundreds of lines (parts per hundred or thousand rather than parts per billion), they can still be limited by similar instrumental systematics and fail to reach the fundamental photon noise limit. In particular, uncontrolled wavelength-dependent changes in the instrumental throughput can lead directly to apparent changes in spectral line strengths. 

The wavelength-dependent throughput of an echelle spectrograph is typically measured and corrected using a broadband calibration source \citep[e.g.,][]{fr_2014,bechter_2019}. An important aspect of this correction is the removal of the echelle blaze function, which dominates the shape of each spectral order. Continuum normalization algorithms \citep[e.g.,][]{rassine_2020} can then be applied to suppress remaining structure in the throughput, which may be observable in the stellar continuum. For stellar spectra that present a clear and smooth continuum, this process can enable the accurate and precise measurement of individual spectral line strengths. 

Measuring precise line strengths in low-mass stars is notably more difficult, owing to the density of features in their spectra that obscures the continuum \citep{allard_1995}. With few (if any) reliable measurements of the continuum, the process of continuum normalization for these stars can be both noise-prone and subjective. However, changes in line strength may still be recovered with reasonable precision, provided that any spectrograph throughput variations are corrected. The performance of many data reduction pipelines in this context is often not fully understood.

In this work we study the EW precision of spectral lines in stellar spectra obtained with the stabilized, fiber-fed, near-infrared Habitable Zone Planet Finder (HPF) spectrograph. We explore the apparent evolution of the stellar spectra and use this evolution to isolate and correct low-level ($\sim1$\% or lower) changes of the wavelength-dependent spectrograph throughput. In Section~\ref{sec:methods} we describe our dataset, processing methods, and line selection. We motivate and describe a correction methodology in Section~\ref{sec:ratio_correction}. In Section~\ref{sec:ew_precision} we demonstrate the resulting improvement in the repeatability of the EW measurement within a day and discuss longer-term effects (days-years). In Section~\ref{sec:periodicity} we analyze the corrected EW time series for stellar activity and rotation-related periodicities. In Section~\ref{sec:throughput_ratio} we characterize the temporal evolution in the throughput of the HPF spectrograph. Finally, we conclude with a summary of our findings in Section~\ref{sec:conclusion}.

\section{Methods}
\label{sec:methods}

\subsection{Habitable-zone Planet Finder}
The Habitable-zone Planet Finder (HPF; \citealt{mahadevan_2012}, \citealt{mahadevan_2014}) is a fiber-fed, stabilized \citep{stefansson_2016}, near infrared Doppler spectrograph, which has been in operation at the Hobby-Eberly Telescope (HET; \citealt{Ramsey_1998}, \citealt{Hill_2021}) since 2018. Its spectral resolving power is $R\approx55,000$ and its bandpass is 810-1280~nm, optimized for Doppler observations of mid-to-late M dwarfs. To maximize Doppler precision, HPF records three spectral channels simultaneously: science and sky channels (fibers from the telescope focal plane) and a calibration channel for simultaneous wavelength calibration (fiber from a calibration bench). As part of the vanguard of high-precision Doppler spectrographs operating in the near-infrared, HPF has provided a valuable testing ground for several efforts to understand and improve instrumental systematic limits on spectroscopic precision (\citealt{ninan_2019}, \citealt{terrien_2021}, \citealt{kanodia_2021}) in addition to the many astrophysical discoveries made using it (\citealt{stefansson_2020}, \citealt{Tran_2021}, \citealt{lubin_stellar_2021}, \citealt{Kanodia_2022}).

Of particular relevance for this work is the suite of equipment and methods for calibrating the throughput of the science channel of HPF. The HPF science fiber, at the HET focal plane, can optionally be fed by the ``Facility Calibration Unit," (FCU) which mimics the telescope beam with light from various calibration sources. HPF can observe two white-light quartz tungsten halogen calibration sources through the FCU: a lamp housed directly in the FCU (referred to here as the ``FCU" flats) and a fiber-coupled (brand name: ``Alpha Bright") source which is installed at the HPF calibration bench (referred to here as the ``Alpha Bright" flats). Both sources produce a relatively flat, broadband spectrum; the primary difference is that the Alpha Bright source appears fainter at the HPF spectrograph owing to losses preceding injection into the HPF science fiber. FCU calibration spectra for the science channel are available with approximately daily cadence. Alpha Bright spectra are not routinely obtained for the science channel because of their comparatively lower flux, requiring long exposure times.

\subsection{Dataset \& Processing}
\label{sec:dataset}
\begin{deluxetable*}{clllllll}[htbp] 
\tablecaption{Description of our stellar dataset \label{tab:dataset}}
\tablehead{\colhead{Star} & \colhead{T$_{\mathrm{eff}}$ (K)} & \colhead{Spectral Type} & \colhead{$P_{\mathrm{rot}}$ (d)} & \colhead{Observations} & \colhead{Exposures} & \colhead{Median S/N} & \colhead{References}}
\startdata
GJ 411     & 3719 & M2 & $56.15 \pm 0.27$ & 95 & 2687 & 437 & 1, 2, 3\\
GJ 699     & 3195 & M3.5--4  & $145 \pm 15$ & 153 & 1456 & 474 & 4, 5 \\
GJ 725 A   & 3433 & M3 & $103.1 \pm 6.1$ & 27 & 328  & 417 & 3, 6 \\
GJ 1093    & 3146 & M5 & $110^{+16}_{-13}$ & 87 & 177 & 164 & 7, 8, 9 \\
Ross 128   & 3192 & M4 & 112.83, $163 \pm 3$ & 64  & 229 & 401 & 10, 11,  12\\
AD Leonis  & 3414 & M3 & $2.2399 \pm 0.0006$ & 51 & 451  & 418 & 13, 14 \\
Teegarden's Star & 3034 & M6 & $99.6 \pm 1.4$ & 63 & 130 & 241 & 15, 16 \\
\enddata
\tablenotetext{}{\textbf{Notes.} Signal to noise ratio is measured per pixel in order index 18, spanning roughly 10635--10770 \AA.
Several rotation periods have been measured for Ross 128, which we further detail in Section~\ref{sec:ross_128}.}
\tablenotetext{}{\textbf{References.} (1) \citealt{hurt_confirmation_2022}; (2) \citealt{1989ApJS...71..245K}; (3) \citealt{diaz_sophie_2019}; (4) \citealt{gonzalez_hernandez_sub-earth-mass_2024}; (5) \citealt{toledo-padron_2019}; (6) \citealt{donati_magnetic_2023}; (7) \citealt{2015AJ....149..106D}; (8) \citealt{fuhrmeister2023carmenes}; (9) \citealt{kaminski_2025}; (10) \citealt{mann_how_2015}; (11) \citealt{shan2024}; (12) \citealt{diez_alonso_2019}; (13) \citealt{houdebine_rotationactivity_2016}; (14) \citealt{morin_2008}; (15) \citealt{dreizler_teegardens_2024}; (16) \citealt{terrien_rotational_2022}.}
\end{deluxetable*}

\begin{figure*}[htbp]
\includegraphics[width=\linewidth]{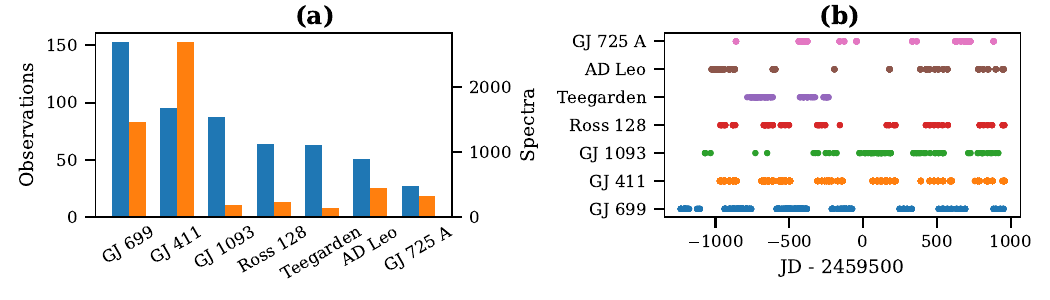}
\caption{(a) Number of observations (blue) and spectra (orange) analyzed for each star. (b) Observation patterns for each star. Points indicate days on which spectra were taken.
\label{fig:dataset}} 
\end{figure*}

We studied spectra from a total of 7 M dwarfs, observed using a mixture of time from the HPF Engineering Program and the HPF Guaranteed Time Observation (GTO) program. A compilation of their stellar and spectral dataset parameters are listed in Table~\ref{tab:dataset}. Exposure and observation information is summarized in Figure~\ref{fig:dataset}. 
Exposures with a signal-to-noise ratio of less than 100 were rejected, where the ratio is measured per pixel in echelle order index 18 of HPF (physical order 57), spanning roughly 10635--10770 \AA. We then proceed with all observations of at least two exposures.
These time series offer the advantages of long and consistent baselines of observations with high signal-to-noise, a mix of active and inactive stellar targets, and some targets with well-known rotational periods. 

We examined spectra processed by the \texttt{HxRGproc}\footnote{\url{https://github.com/indiajoe/HxRGproc}} package \citep{ninan_2018}, which performs non-linearity corrections and bias fluctuation corrections before creating the flux image from the raw up-the-ramp data generated by the HPF array. This flux image was then optimal extracted \citep{optimal_1986, marsh_1989, piskunov_2002} or flat-relative optimal extracted \citep{fr_2014} to obtain the HPF stellar spectra. All spectra taken prior to $\sim$June 2022 utilize optimal extraction while later spectra use flat-relative optimal extraction. In either case, the pipeline provides one-dimensional extracted spectra with associated estimates of the variance for each pixel (accounting for fundamental photon and detector noise), for each of the 28 echelle orders of HPF.

For analysis of these extracted spectra, we used the \texttt{hpfspec}\footnote{\url{https://github.com/gummiks/hpfspec}} package \citep{jones_2024}, which performs de-blazing, (i.e., dividing by a white-light spectrum to remove the blaze function which dominates the spectral shape of each order) subtraction of the sky spectrum for stellar targets, barycentric corrections calculated via the \texttt{barycorrpy}\footnote{\url{https://github.com/shbhuk/barycorrpy}} package\citep{kanodia_2018}, and normalization by dividing by the median flux within the echelle order. For the optimal extracted spectra, the standard flat and blaze correction was done by dividing with an average Alpha Bright lamp spectra taken in September 2018 extracted using the same algorithm. As described in Section~\ref{sec:throughput_ratio}, we also tested the use of quartz FCU flats taken on the same day as a given stellar observation for optimal extracted spectra. For the flat-relative optimal extracted spectra, a Quartz FCU spectrum (taken in 2022) was used as the relative flat during the extraction. In a post-processing step for the extracted data, the spectral energy distribution (SED) of the quartz FCU source was multiplied with the extracted spectra in order to maintain backwards compatibility with the original optimal extracted data. This was not needed for our analysis, and so we removed it by dividing out the same.

As described below, we experimented with the choice of reference spectrum used for the de-blazing step for optimal extracted spectra. Our default option was to use a universal white-light spectrum, for which we used an Alpha Bright spectrum obtained in 2018. We also tested the use of FCU flats taken on the same day as a given stellar observation (as described in Section~\ref{sec:throughput_ratio}).

Given that telluric corrections can leave residual effects at the 1\% or higher level \citep{ulmer-moll_2019}, we opted not to telluric-correct these spectra and instead examined lines with minimal telluric contamination ($<$ 2.5\% depth) and variability as described below. While this approach is sufficient for describing and addressing throughput variation issues here, we note that access to the astrophysical signals in many more spectral lines would be enabled with reliable telluric correction \citep[e.g.,][]{2015A&A...576A..77S,2014SPIE.9149E..05A,2019AJ....158..164B,2022PASP..134k4509C}.

\subsection{Equivalent Width}
\label{sec:EW}

For individual absorption lines in our stellar spectra, we compute (pseudo)-equivalent width (EW) as normally defined:

\begin{equation}
    \mathrm{EW} = \sum_{\lambda_1}^{\lambda_2} (1-F_{\lambda}/F_c)d\lambda,
\end{equation}
where $\lambda_1$ and $\lambda_2$ are defined as our wavelength limits for the specified feature, $F_{\lambda}$ is the stellar flux at wavelength $\lambda$, and $F_c$ is the (pseudo-)continuum flux at $\lambda$. We use a universal bound of 1 Å centered at each feature in our computation of EW, finding similar results using both larger and smaller bounds. The (pseudo-)continuum flux is defined in our analysis by a value of 1 in the normalized spectra.

We note that the choice of (pseudo-)continuum can be noisy and plagued by systematic effects for the complicated spectra of M dwarf stars, and this presents a clear challenge for any attempt to define an ``absolute" EW for a spectral line in the spectra of these stars. We emphasize that the analysis we present here focuses only on the precision (i.e. repeatability) of the EW measurements, and we do not address the absolute values of these measurements.

We calculated the uncertainty for our EW measurements using the variances reported by the HPF pipeline. Based on these variances, we used a Monte Carlo (MC) approach with 10000 iterations to inject random noise to each pixel proportional to the pipeline-estimated one dimensional variance, recalculating the EW, and taking the median of the resulting distribution as our EW value, and the 84th and 16th percentiles (i.e. 1$\sigma$ range) as our upper and lower expected EW uncertainties, respectively. Propagating the pipeline-estimated one dimensional uncertainties yields similar values; we utilize our approach for its robustness in accounting for pixels on the edge of the integration window.

\begin{figure*}[htbp]
\includegraphics[width=\linewidth]{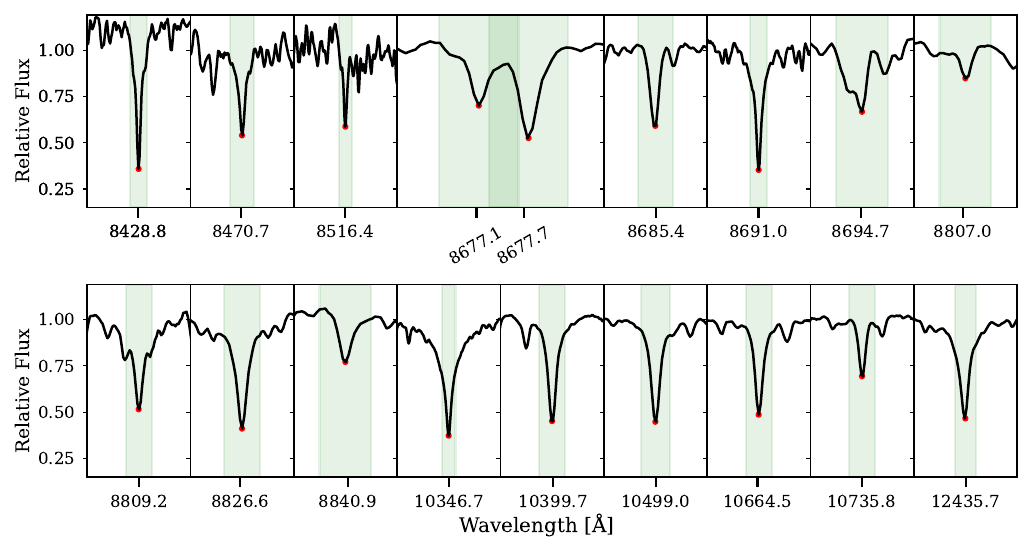}
\caption{Our selection of features for a GJ 699 spectrum taken on 2019 March 19. EW bounds are shown in green; overlapping features are shown in a wide box, with darker green indicating regions of overlap in the EW computation. All EW bounds are 1 Å centered at the feature. \label{fig:ew_bounds}}
\end{figure*}

\subsection{Line Selection}
\label{sec:line selection}
An important criterion for our line selection was to avoid telluric contamination. We used an atmospheric simulation from TAPAS (Transmissions of the AtmosPhere for AStromomical data; \citealt{bertaux_tapas_2014}) to model telluric absorption. We selected 18 of the strongest spectral absorption lines within the echelle orders of least telluric contamination (see Figure~\ref{fig:ew_bounds}). We list the lines in Table~\ref{tab:line_list}, compiled from the Vienna Atomic Line Database (VALD; \citealt{ryabchikova_major_2015}).

Despite being in regions of low telluric contamination, these lines can still be impacted by tellurics at some level, due to the Doppler shift between the observer and stellar rest frames, which varies over time and among targets. So, before performing further analysis on these lines (Sections~\ref{sec:ratio_correction} and~\ref{sec:measured_uncertainty}), we estimated the severity of the telluric contamination on a line-by-line and target-by-target basis. Firstly, we measured the EW (Section~\ref{sec:EW}) for each selected line in each spectra for a given star. The 3-sigma range of the resulting values quantifies the observed EW variation for each line in each star.

We estimate the telluric contribution to this observed EW variation by shifting our TAPAS telluric model into the stellar rest frame (accounting for barycentric \citep{kanodia_2018} and stellar radial velocities in each epoch of observation). We then measure the EW of the shifted telluric model within the specified spectral line window. The resulting range of variation for each line and target provides an estimate for the amount of the measured EW variation resulting from barycentric shifts of the telluric spectrum.

\begin{figure*}[htbp]
\includegraphics[width=\linewidth]{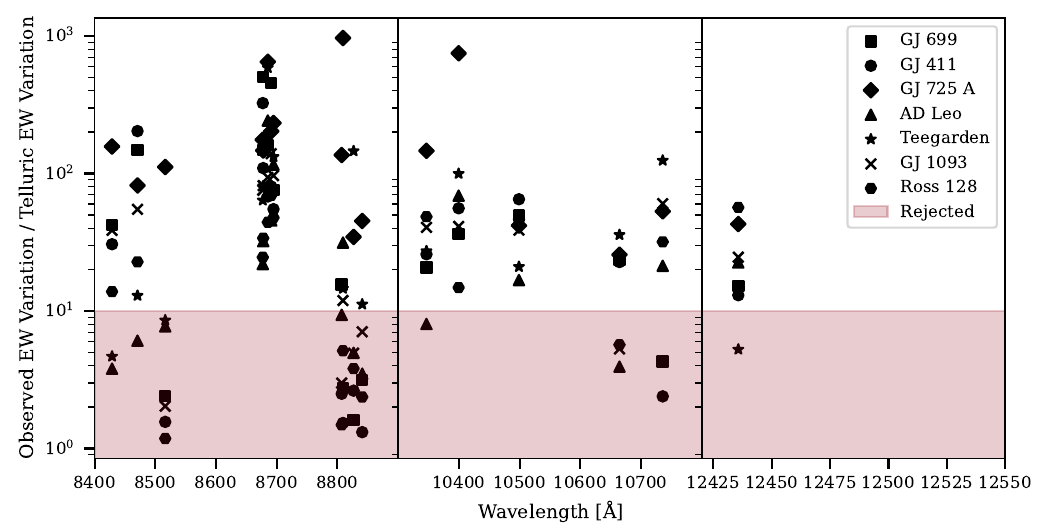}
\caption{Ratio of observed EW variation with estimated telluric EW variation for all features and stars considered. Observed EW variation was quantified through its 3$\sigma$ range, while telluric EW variation was quantified by its range. For a given star, we do not proceed with further analysis on those lines for which observed EW variation is $<$10x telluric EW variation, indicated by the red region.\label{fig:ew_tell_variation}} 
\end{figure*}

Finally, we proceed only with lines for which the observed (3-sigma) EW range is $>$10x that of the estimated barycentric-induced variation attributable to telluric lines (see Figure~\ref{fig:ew_tell_variation}). This amounts to a maximal telluric line depth of 2.5\%, with the majority of spectral lines having no associated telluric lines stronger than 1\%. We additionally remove any lines demonstrating visible telluric contamination, or which register clear power at one year in their EW periodograms (see Section~\ref{sec:methods_periodicity}). We refer to these lines as ``telluric-free" for simplicity, but they are still subject to some baseline of telluric contamination. For example, we note that the 12435.67 Å KI line (Table~\ref{tab:line_list}), which presents telluric variation at a few percent (Figure~\ref{fig:ew_tell_variation}), has nonetheless previously proven effective in tracing stellar rotation manifesting in the EW at a similar level \citep{terrien_rotational_2022}. 

\begin{deluxetable*}{cccccccccc}
\tablecaption{Spectral lines used to compute equivalent widths \label{tab:line_list}}
\tablehead{\colhead{Ion} & \colhead{Wavelength (\AA)} & \colhead{Land\'e $g$-Factor} & \colhead{GJ 699} & \colhead{GJ 411} & \colhead{GJ 725 A} & \colhead{AD Leo} & \colhead{Teegarden} & \colhead{GJ 1093} & \colhead{Ross 128}}
\startdata
Ti I   & 8428.82  & 1.00 & \checkmark & \checkmark & \checkmark & \texttimes & \texttimes & \checkmark & \checkmark \\
Fe I   & 8470.73  & 2.49 & \checkmark & \checkmark & \checkmark & \texttimes & \checkmark & \checkmark & \checkmark \\
Fe I   & 8516.41  & 1.83 & \texttimes & \texttimes & \checkmark & \texttimes & \texttimes & \texttimes & \texttimes \\
Fe I   & 8677.13  & 1.50 & \checkmark & \checkmark & \checkmark & \checkmark & \checkmark & \checkmark & \checkmark \\
Ti I   & 8677.76  & 1.19 & \checkmark & \checkmark & \checkmark & \checkmark & \checkmark & \checkmark & \checkmark \\
Ti I   & 8685.37  & 0.99 & \checkmark & \checkmark & \checkmark & \checkmark & \checkmark & \checkmark & \checkmark \\
Fe I   & 8691.01  & 1.66 & \checkmark & \checkmark & \checkmark & \checkmark & \checkmark & \checkmark & \checkmark \\
Ti I   & 8694.72  & 0.50 & \checkmark & \texttimes & \checkmark & \checkmark & \checkmark & \checkmark & \checkmark \\
Fe I   & 8807.04  & 1.02 & \checkmark & \texttimes & \checkmark & \texttimes & \checkmark & \texttimes & \texttimes \\
Mg I   & 8809.18  & 1.00 & \texttimes & \texttimes & \checkmark & \texttimes & \texttimes & \checkmark & \texttimes \\
Fe I   & 8826.64  & 1.49 & \texttimes & \texttimes & \checkmark & \texttimes & \texttimes & \texttimes & \texttimes \\
Fe I   & 8840.86  & 1.50 & \texttimes & \texttimes & \checkmark & \texttimes & \texttimes & \texttimes & \texttimes \\
Ca I   & 10346.65 & 1.00 & \checkmark & \checkmark & \checkmark & \texttimes & \texttimes & \checkmark & \checkmark \\
Ti I   & 10399.65 & 1.13 & \checkmark & \checkmark & \checkmark & \checkmark & \texttimes & \checkmark & \checkmark \\
Ti I   & 10498.99 & 1.05 & \checkmark & \texttimes & \checkmark & \checkmark & \checkmark & \checkmark & \checkmark \\
Ti I   & 10664.54 & 0.87 & \checkmark & \checkmark & \checkmark & \texttimes & \texttimes & \texttimes & \texttimes \\
Ti I   & 10735.80 & 1.09 & \texttimes & \texttimes & \checkmark & \checkmark & \texttimes & \checkmark & \checkmark \\
K I    & 12435.67 & 1.33 & \checkmark & \checkmark & \checkmark & \texttimes & \texttimes & \checkmark & \checkmark \\
\enddata
\tablenotetext{}{\textbf{Notes.} Data taken from the VALD (Vienna Atomic Line Database) database. Wavelengths are valid in vacuum. Land\'e $g$-factor for the 12435.67 K~I line taken from \citealt{reiners_magnetism_2022}. The checkmark indicates a given line is used for that star, and the cross indicates that line is not used.}
\end{deluxetable*}

\subsection{Ratio Correction}
\label{sec:ratio_correction}

The precision of the EW measurement is limited, in part, by the quality of the determination of the pseudo-continuum. Wavelength-dependent changes in the instrumental throughput can cause changes in the apparent location of the pseudo-continuum, and if uncorrected can inject additional noise into the EW measurement.

To minimize the impact of this noise, we developed a method to evaluate and remove the apparent instrumental throughput variations in our dataset. In our spectra, we distinguished the ``high frequency" content of the spectrum (i.e., the spectral lines themselves) from the systematically varying ``low frequency" component, presuming that the low-frequency component is dominated by the instrumental throughput. We isolated this time-variable low-frequency component by computing smoothed ratios of the stellar spectra.

\begin{figure*}[htbp]
\includegraphics[width=\linewidth]{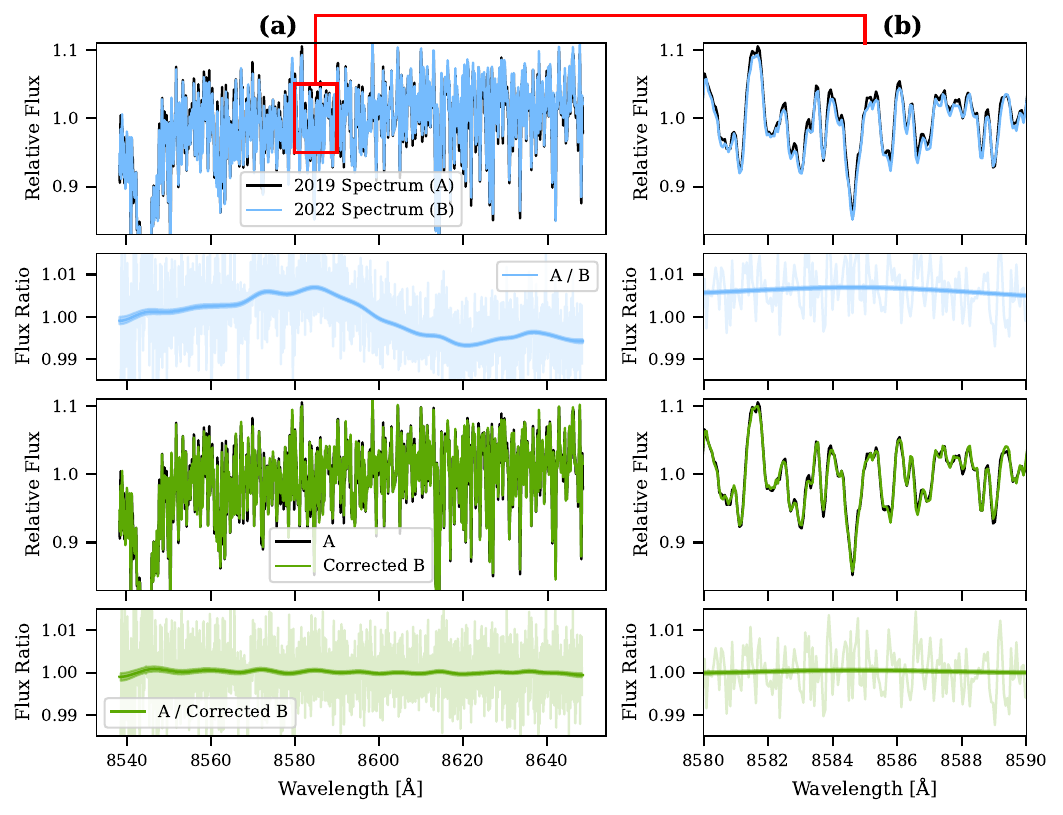}
\caption{\textbf{(a)} Example of ratio correction within echelle order index 4 for a 2022 February 28 GJ 699 spectrum, using a 2019 March 19 GJ 699 spectrum as reference. The second panel shows their spectral ratio in blue with the smoothed version in darker blue. The thickness of the smoothed ratio corresponds to its MC-generated uncertainty derived from pipeline-reported 1-dimensional pixel variances. The inverse of the smoothed ratio is applied to correct out the low-frequency spectral changes in the third panel. A ratio between the corrected spectrum and the reference spectrum is formed in the last panel. \textbf{(b)} Same as (a), but zoomed in on a 10 Å range within the center of the echelle order (indicated in red).
\label{fig:ratio_correction}}
\end{figure*}

For a given star, we fixed a reference spectrum (see the black spectrum in the top panel of Figure~\ref{fig:ratio_correction}). We model the reference spectrum $A(\lambda)$ and an arbitrary target spectrum $B(\lambda)$ as products of low-frequency and high-frequency components. That is,
\begin{eqnarray}
    &A(\lambda) = A_h(\lambda) A_l(\lambda) \\
    &B(\lambda) = B_h(\lambda) B_l(\lambda),
\end{eqnarray}    
where the $h$ subscript denotes the high-frequency component, and $l$ the low-frequency component. Loosely speaking, the high-frequency component can be thought of as dominated by the stellar and telluric spectral lines (which are of physical interest) and the low-frequency component as dominated by the instrumental throughput (e.g., the blaze function of the diffraction grating).\footnote{This is not a strict or precise separation: detector imperfections can manifest as throughput variations at the ``high-frequency" pixel scale or smaller, and the stellar spectral energy distribution is an astrophysically interesting observable that manifests at ``low frequencies."} We seek to clean our measurements of the former from uncontrolled variations in the latter, which is to say that we aim to isolate $B_h(\lambda)$ from $B_l(\lambda)$.

We carry out this correction by forming a smoothed spectral ratio. We use \texttt{SpectRes}\footnote{\url{https://github.com/ACCarnall/SpectRes}} \citep{carnall_spectres_2017} to carry out a flux-conserving resampling of flux values onto a common wavelength grid within each echelle order, and calculate the ratio $A(\lambda)/B(\lambda)$. We remove outlier pixels beyond 3 standard deviations, filling these pixels with a value of 1. We then smooth the ratio using the \texttt{gaussian\_filter1d} function from \texttt{scipy.ndimage}\footnote{\url{https://github.com/scipy/scipy}} with a sigma of 50 pixels (several times wider than a typical atomic absorption line). For the pair of spectra considered, this smoothed ratio represents a snapshot of how the low-frequency throughput appears to have changed. That is, taking the smoothing function as $f_s$ (and suppressing the $\lambda$ for clarity):

\begin{eqnarray}
    f_s\left(\frac{A}{B}\right) &=& f_s\left(\frac{A_h A_l}{B_hB_l}\right),\label{eq:first}\\
    &\approx& f_s\left(\frac{A_h}{B_h}\right) f_s\left(\frac{A_l}{B_l}\right). \label{eq:linear}\\
    &\approx&\frac{A_l}{B_l}. \label{eq:final}
\end{eqnarray}
Equation \ref{eq:linear} approximately follows from Equation \ref{eq:first} owing to the linearity of $f_s$ and assuming that the width of the smoothing function is much smaller than the length scale of the low-frequency components. Equation \ref{eq:final} then follows because the ratio of the high-frequency components is assumed to be approximately stationary around 1, and the smoothing function is chosen to admit the low-frequency components. 

In our simplified model, the ratio $A_l/B_l$ embodies the uncontrolled throughput change that we wish to correct; we ``undo" these apparent changes by applying the inverse ratio to the target spectrum (see the green spectrum in the second panel from the bottom of Figure~\ref{fig:ratio_correction}). That is, we generate the ``corrected" version $B_{cor}(\lambda)$ via (again suppressing $\lambda$):
\begin{eqnarray}
B_{cor} &=& B \, f_s\left(\frac{A}{B}\right) \\
     &\approx& B \frac{A_l}{B_l}  \\
     &=& B_h B_l \frac{A_l}{B_l} \\
     &=& B_h A_l,
\end{eqnarray}
registering the target and reference spectra with an equivalent low-frequency throughput component $A_l$. 

By performing this ratio correction on all spectra with respect to a singular reference spectrum for each stellar target, all spectra from that target effectively share the reference low-frequency structure ($A_l$), while maintaining high-frequency temporal variability ($B_h$ for each target spectrum $B$). For each star, we chose the earliest available spectrum as the reference spectrum (unless otherwise specified). This choice was simply so that we could emphasize the evolution of the spectra relative to a certain time. Since our method depends only on the temporal stability of low-frequency spectral information and not on the unique structure of the chosen reference spectrum, we expect our results to be independent of our choice of reference spectrum; a selection of tests confirms this.

\subsection{Measured Precision}
\label{sec:measured_uncertainty}

To quantify the precision level at which we are measuring EW for a given feature, both before and after applying the ratio correction, we study the variation of EW measurements across short time spans ($\sim$1 hour) for individual stellar targets. In order to map this variability to measurement precision, we presume that actual variations in the line strengths are negligible over these time spans (i.e., that astrophysically driven variations and telluric effects are sufficiently small at these timescales). To treat flares, we visually compare the EWs of our selected lines with EWs of the near-infrared Ca triplet, which is known to trace chromospheric activity; we remove spectra corresponding to strong flaring activity, although we do not note any appreciable effect on the equivalent width precision at these time scales for our selected lines.

We examine such short-scale precision in detail for GJ 411, GJ 699, AD Leo, and GJ 725 A, the stars in our dataset with many observing nights of at least 10 exposures. For each star, we consider only those lines for which observed EW variation is at least 10x estimated telluric variation (see Section~\ref{sec:line selection}). We compute the standard deviation $s_{\mathrm{EW}}$ of the equivalent widths both before and after application of the ratio correction, as well as the mean pipeline-reported(see Section~\ref{sec:EW} for the pipeline approach) uncertainty $\sigma_{\mathrm{EW}}$ across the observation session. We then compare these metrics to determine the short-term precision results upon application of the ratio correction. We summarize the results in Section~\ref{sec:ew_precision}.

Variations in precipitable water vapor (PWV) can introduce additional uncertainty beyond the photon and detector noise accounted for by the pipeline. We investigated typical variations in PWV at the McDonald Observatory on the time scale in question ($\sim$1 hour) and found via TAPAS simulations that the effect is negligible relative to the scale of the pipeline uncertainty. Therefore, we do not incorporate a telluric term in our uncertainty computation.

\subsection{Periodicity Analysis}
\label{sec:methods_periodicity}

Magnetic activity on the surface of a star can affect the measured strength of various spectral lines. When such regions of magnetic activity (spots and faculae/plages) rotate in and out of view of the spectrograph, periodic modulations at the rotation period of the star can often be seen in the EWs of these spectral lines. Therefore, we investigated our EW time series for evidence of periodic modulations.

\subsubsection{Generalized Lomb-Scargle Periodogram}

We use the Generalized Lomb-Scargle (GLS) periodogram as implemented in the \texttt{GLS}\footnote{\url{https://github.com/mzechmeister/GLS}} package \citep{gls_2009} to fit sine waves to our EW time series. In addition to studying individual spectral features, we also examined periodicity in EW values summed across all telluric-free features.

When stellar rotation periods are similar to the length of an observing season, as often occurs for slowly rotating M Dwarfs, aliasing of the periodic signal can become prominent in the output periodogram spectrum. In particular, 1-year sampling aliases are often prominent due to the yearly repetition of observation patterns and can lead to false positive exoplanet detections if not properly identified as emerging due to stellar activity rather than planetary Doppler shifts (\citealt{ribas_candidate_2018}, \citealt{lubin_stellar_2021}). Therefore we search periodograms for periodicity at both the stellar rotation period and its nearby aliases. The general characteristic 1-year sampling alias period is given by:

\begin{equation}
\label{eq:alias}
    P_{\text{alias}} = \biggl( \frac{1}{P_{\text{rot}}} \pm \frac{m}{365}\biggr)^{-1},
\end{equation}
where $P_{\text{rot}}$ is the stellar rotation period in days and $m$ is an integer. We searched frequencies corresponding to periods of 2-500 days and estimate the false-alarm probability (FAP) of periodic signals using \texttt{GLS}.

\subsubsection{Gaussian Process Analysis}

A Gaussian Process (GP) model is a flexible framework for Bayesian inference which constrains underlying characteristics of the dataset whose manifestations are stochastically-driven \citep{Rasmussen_Williams}. GPs have been used frequently in recent years to model the formation and dissipation of regions of stellar magnetic activity, whose stochastic nature often does not lend itself to a deterministic function (\citealt{haywood2014planets}, \citealt{rajpaul2015gaussian}, \citealt{aigrain2023gaussian}).

A GP model consists of a mean function and a kernel function, which serves to parameterize the covariance matrix of the data points. The Quasi-Periodic (QP) kernel is commonly used for modeling stellar activity, with an element in the covariance matrix $C_{ij}$ given as

\begin{equation}
    C_{ij} = \eta_1^2 \exp \left[ - \frac{|t_i-t_j|^2}{\eta_2^2} - \frac{\sin^2(\pi|t_i-t_j|/\eta_3)}{2\eta_4^2}\right]
\end{equation}

where parameters $\eta_i$ are often referred to as ``hyper-parameters". In particular, $\eta_1$ provides the scale of deviations from the mean function $\gamma$, while $\eta_2$ dictates the time scale at which two data points are correlated, $\eta_3$ provides the characteristic period of variation, and $\eta_4$ dictates the extent to which oscillations stray from sinusoidal motion within a given period. From a physical perspective, $\eta_2$ scales with the typical lifetime of regions of magnetic activity, while $\eta_3$ can be interpreted as the stellar rotation period (\citealt{camacho2023modelling}, \citealt{yu2024modelling}). Pipeline-estimated uncertainties are included for diagonal elements of the covariance matrix, with an additional uncorrelated white noise ``jitter" term $\sigma$ fitted in the GP.

A GP is conditioned on the dataset (subject to priors) by evaluating the marginal log likelihood function

\begin{equation}
    \label{eq:log_likelihood}
    \ln\mathcal{L} = -\frac{1}{2} \mathbf{r}^T \mathbf{C}^{-1} \mathbf{r} - \frac{1}{2} \ln |\mathbf{C}| - \frac{N}{2} \ln 2 \pi,
\end{equation}

where $\mathcal{L}$ is the likelihood, $N$ is the number of data points, $\mathbf{C}$ is the covariance matrix, and $\mathbf{r}$ is the residual vector, namely the observed value minus the computed value.

We implement a GP with our summed EW time series providing the dataset. The role of this GP is therefore to provide an complementary approach to the traditional GLS periodogram analysis in extracting the stellar rotation period, with the QP kernel utilized to model the quasi-periodic nature of the variations.

We additionally compare the Bayesian information criterion (BIC) of the GP model with that of a flat line, where only $\gamma$ and $\sigma$ are fitted. Following \citep{kass_1995}, we approximate the Bayes Factor (BF) between the GP model and the flat line via $\ln(\text{BF}) \sim \frac{\Delta \text{BIC}}{2}$, where $\ln(\text{BF}) > 5$ is considered significant.

The GP was implemented via the Quasi-Periodic kernel in \texttt{RadVel} \footnote{\url{https://github.com/California-Planet-Search/radvel}} \citep{radvel}. The parameters undergo maximum a posteriori (MAP) fitting of likelihood via Powell's Method \citep{powell1964efficient}. The $\eta_1$, $\eta_2$, and $\eta_4$ parameters were sampled in log space due to the several orders of magnitude expressed within their priors. A Markov Chain Monte Carlo (MCMC) via the \texttt{emcee} package \footnote{\url{https://github.com/dfm/emcee}} \citep{emcee} as implemented in \texttt{RadVel} is then performed around the optimized parameter values to sample the posterior distribution. 3 ensembles of 75 walkers each were iterated for 45,000 steps each, or until all chains were determined by \texttt{RadVel} to have converged.

\subsection{Flux Ratio Evolution}

To better understand the nature of the changing spectral ratios, we examine the ratios of GJ 411 and GJ 699 (the two stars with the most spectra in our dataset) in their partially overlapping observing seasons. We present the corresponding dataset in Table~\ref{tab:spec_counts}. 

Common mode evolution of the ratios between the two stars would be consistent with instrumental throughput drift, and structure within these ratios and their changes may be suggestive of certain subsystems of the telescope or instrument. For example, common structure in spatially neighboring orders on the detector would be consistent with detector-related effects.

We study the variation of these ratios on day-month scales by de-blazing and then averaging spectra of S/N $>$ 100 on each of the two days of interest, taking their ratio and smoothing as in Section~\ref{sec:ratio_correction}. We also study variation on a longer scale by averaging across each two observing seasons and taking the resulting ratio. We use both the singular Alpha Bright and daily FCU flats in the de-blazing process for optimal extracted spectra; we also study the ratio of the FCU flats themselves over time. 

\begin{deluxetable*}{lcccc}
\tablecaption{Spectral counts for ratio over time analysis\label{tab:spec_counts}}
\tablehead{
\colhead{Star} & 
\colhead{Total spectra optimal} & 
\colhead{Time span optimal [d]} & 
\colhead{Total spectra flat-relative optimal} & 
\colhead{Time span flat-relative optimal [d]}
}
\startdata
GJ 411 & 1163 & 1151 & 184 & 441 \\
GJ 699 & 449  & 1147 & 85  & 412 \\
\enddata
\end{deluxetable*}

\section{Results}
\label{sec:Results}
We explore the performance of the ratio correction in EW precision over time in Section~\ref{sec:ew_precision} and in periodicity attributable to the stellar rotation period in Section~\ref{sec:periodicity}. In Section~\ref{sec:throughput_ratio}, we analyze flux ratios in overlapping observing seasons of GJ 411 and GJ 699 to characterize instrumental evolution over time.

\subsection{Equivalent Width Precision}
\label{sec:ew_precision}

\subsubsection{Short-term Precision}

\begin{figure*}[htbp]
\includegraphics[width=\linewidth]{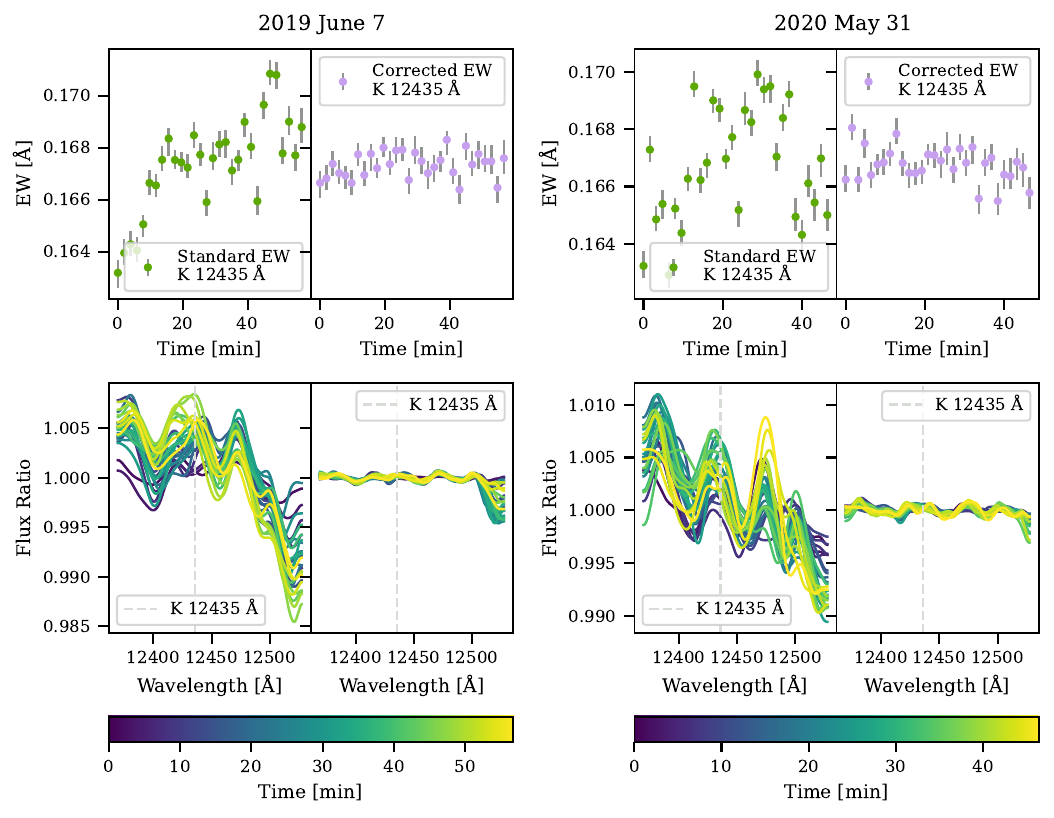}
\caption{Several examples of variation over$~\sim$45 minutes in 12435.67 Å KI EW for GJ 411. The left side corresponds to spectra taken on 2019 June 7 while the right side corresponds to 2020 May 31. The top plots show the respective EW time series, both before (green) and after (purple) application of the ratio correction. The bottom plots show smoothed flux ratios with respect to the first spectrum taken in each example. The color of each spectrum indicates when it was taken relative to the first spectrum, specified by the color bars below. The location of the KI line in the spectrograph rest frame is indicated with a dashed line.
\label{fig:short_scale_variations}}
\end{figure*}

\begin{figure*}[htbp]
\includegraphics[width=\linewidth]{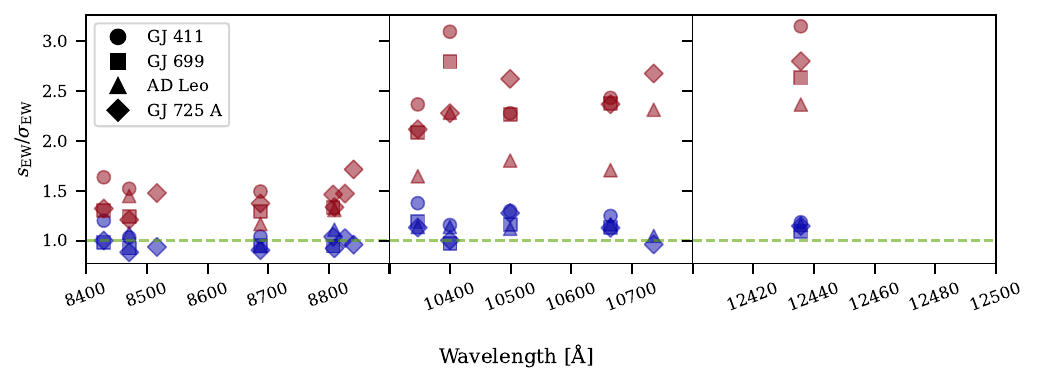}
\caption{A comparison between observed EW variation $s_{\mathrm{EW}}$ and pipeline-generated EW uncertainty $\sigma_{\mathrm{EW}}$ at short time-scales both before (red) and after (blue) application of the ratio correction. For each telluric-free spectral line, the ratio $s_{\mathrm{EW}}/\sigma_{\mathrm{EW}}$ is formed on all observation days with $\geq$10 exposures, and the median value is reported. Five features in the  $8670-8700$ Å range are visually combined due to their physical proximity and similar values. The dotted green line denotes the threshold at which observed variation in corrected equivalent width values matches pipeline-expected uncertainty.
\label{fig:uncertainty_vs_wavelength}}
\end{figure*}

\begin{figure*}[htbp]
\includegraphics[width=\linewidth]{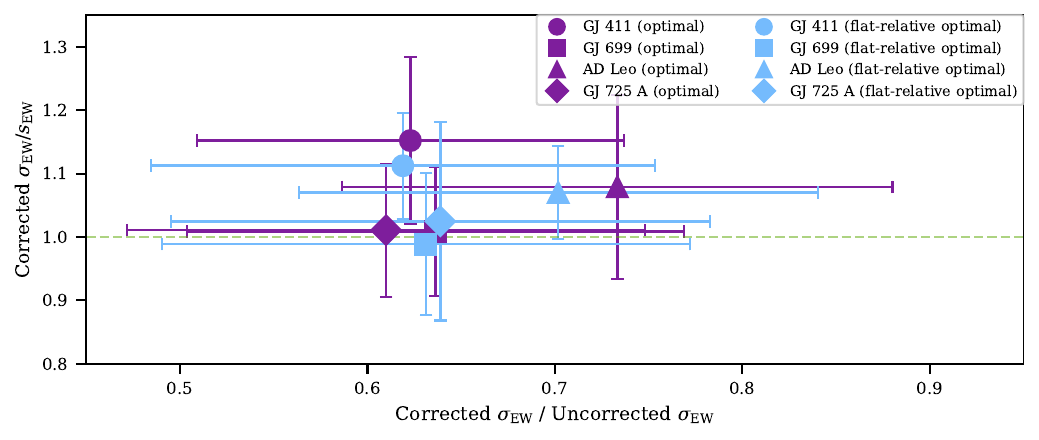}
\caption{A summary of the effects of the ratio correction on precision. We compute observed EW variation $s_{\mathrm{EW}}$ and pipeline-generated EW uncertainty $\sigma_{\mathrm{EW}}$ for telluric-free lines at short time-scales both before and after applying the ratio correction, and form the corrected $\sigma_{\mathrm{EW}}/s_{\mathrm{EW}}$ and corrected $\sigma_{\mathrm{EW}}$ / uncorrected $\sigma_{\mathrm{EW}}$ ratios. We compute the median of these ratios across all days of $\geq$10 exposures, and finally report the mean and 1-sigma spread across all telluric-free features for a given star. Datasets are separated into the optimal (purple) and flat-relative optimal (blue) eras. The dotted green line denotes the threshold at which observed variation in corrected equivalent width values matches pipeline-expected uncertainty.\label{fig:precision_summary}}

\end{figure*}

As shown in Figure~\ref{fig:short_scale_variations}, uncorrected short-term EW time series often show variability above the 1\% level, well above the pipeline-estimated uncertainty level (generally $\sim$0.1\%). Applying the ratio correction to spectra de-blazed with Alpha Bright flats leads to improvements of a factor of 1.2 -- 3 in the short-term precision of telluric-free features of GJ 411, GJ 699, GJ 725 A, and AD Leo, as shown in Figure~\ref{fig:uncertainty_vs_wavelength}. The majority of lines demonstrate precision within 1.1 -- 1.2x of the pipeline-estimated uncertainty level. Averaged across all telluric-free features, each star shows an improvement in precision of at least 25\% (see Figure~\ref{fig:precision_summary}). Precision levels for optimal and flat-relative spectra are comparable, both before and after application of the ratio correction (see Figure~\ref{fig:precision_summary}).

Figure~\ref{fig:short_scale_variations} also shows that the short-term drifts in both the uncorrected EWs and the shapes of the ratios exhibit a ``relaxation" pattern: the first few spectra are markedly different from later ones. This type of correlated drift behavior is not ubiquitous, but does appear across spectral orders in some $\sim$hour-long exposure series for both of these bright M dwarfs. We did not undertake a systematic examination of this particular behavior, but we note that this is qualitatively similar to what one might expect from spatially structured persistence from charge traps which is known to afflict HxRG arrays \citep[e.g.,][]{tulloch_2018}.

\subsubsection{Long-term Precision}
\label{sec:long-term precision}

\begin{figure*}[htbp]
\includegraphics[width=\linewidth]{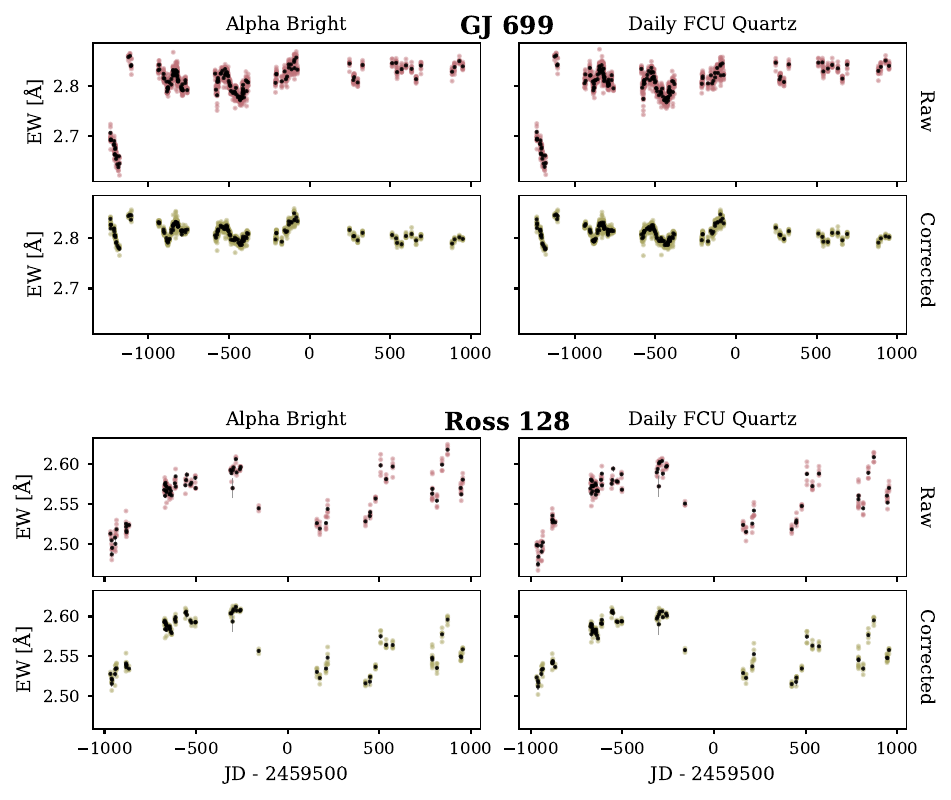}
\caption{EW time series for both GJ 699 (top) and Ross 128 (bottom). For each star, the left side uses the standard Alpha Bright flat in the de-blazing process, while the right side uses daily FCU flats. Within each flat method, uncorrected EW values are shown on top (green) while the ratio corrected time series is shown on bottom (purple). EW values are summed across all telluric-free features. Daily-binned daily points are plotted in black with unbinned colored circles behind.}
\label{fig:GJ_699_Ross_128_time_series}
\end{figure*}

The reduction of EW scatter upon application of the ratio adjustment can help uncover underlying long-term (days-years) temporal structure attributable to stellar activity. We observe a clear visual resolution in rotation-related equivalent width modulation for GJ 699, with daily and day-to-day scatter drastically reduced (see Figure~\ref{fig:GJ_699_Ross_128_time_series}). Offsets between observing seasons attributable to instrumental behavior vanish upon application of the ratio correction. Using FCU flats matched to the day of observation does not consistently improve these observing season offsets to the level that our correction does.

While suppressing systematic seasonal offsets, our correction also appears to leave long-term astrophysical variability intact, as seen in measurements of Ross 128 (Figure~\ref{fig:GJ_699_Ross_128_time_series}). This star shows the largest amount of long-term EW variation in the stars that we studied; a potential $\sim$4-5 year cycle is visible in Figure~\ref{fig:GJ_699_Ross_128_time_series} and is consistent with independent findings of a $\sim$5 year activity cycle by \citet{bustos_ross_2019}, which we detail in Section~\ref{sec:ross_128}.

\subsection{Rotation Period Measurements}
\label{sec:periodicity}

We present here our measurements of the stellar rotation periods of four M-Dwarfs from our sample: GJ 699, Teegarden's Star, Ross 128, and GJ 1093, via a combination of periodogram analysis and GP fitting (see Section~\ref{sec:methods_periodicity}). We are able to recover strong periodogram peaks for each of these four targets at a period attributable to stellar rotation. We present our analysis of each of these stars in the proceeding sections, with corner plots in Figures~\ref{fig:corner_GJ_699_teegarden} and~\ref{fig:corner_Ross_128_GJ_1093}. For the other targets in our sample, we provide their time series and periodograms in Figures~\ref{fig:gj_725_a}-\ref{fig:ad_leo}.

For the four targets which present strong GLS periodogram peaks at the rotation period, we also injected noise into the spectra and examined the resulting periodograms for evidence of rotational modulation. We find that all four targets present significant isolated peaks at the period in question down to a S/N of $\sim$100, with the targets with larger EW amplitudes (GJ 699 and Ross 128) presenting useful information down to a S/N of $\sim$25. The corrected periodogram presents stronger peaks than the uncorrected periodogram down to the same S/N regimes.

For these targets, we find that using uniformed priors for all of the hyper-parameters in the GP often admits a low, steady baseline of counts across the prescribed priors, resulting in complex hyper-parameter correlations and posterior distributions.
The primary objective of our GP is to provide an complementary comparative analysis between the uncorrected and corrected EWs with respect to the rotation period measurement, along with the GLS analysis. In particular, our aim is not necessarily to show that we can recover the rotation period along with a well-behaved GP model using the minimally informed priors; although we find peaks in the period term $\eta_3$ attributable to the stellar rotation period, there are often other modes evident in the period spectrum and the overall model is not constrained enough to provide a useful analysis of the dataset. Therefore, we use for $\eta_3$ a soft 15 day Gaussian prior centered on the GLS peak associated with the stellar rotation period. We find that both the posterior distributions and correlations are much better behaved, beyond simply the periodic term. The resulting period peaks are generally consistent with peaks observed in the period spectrum of the uninformed GP. We therefore use this 15 day Guassian prior for our GP analysis.

We find that the posterior distributions of the period hyper-parameter for our corrected EWs are moderately to significantly better constrained than for uncorrected EWs, depending on the target (Table~\ref{tab:posterior}).

\subsubsection{GJ 699}
\label{sec:gj_699}

The rotation period of GJ 699 (Barnard's Star) has been measured on many occasions \citep[e.g.,][]{benedict_1998, toledo-padron_2019, fouque_2023, donati_magnetic_2023, gonzalez_hernandez_sub-earth-mass_2024}. A previous analysis of HPF data through 2021 with the KI 12435.6 \AA \, line (Table~\ref{tab:line_list}, \citealt{terrien_2021}) showed agreement with the value of $145 \pm 15$ d reported by \citealt{toledo-padron_2019}, which has been generally consistent with the other rotation period measurements of the star.

\begin{figure*}[htbp]
\includegraphics[width=\linewidth]{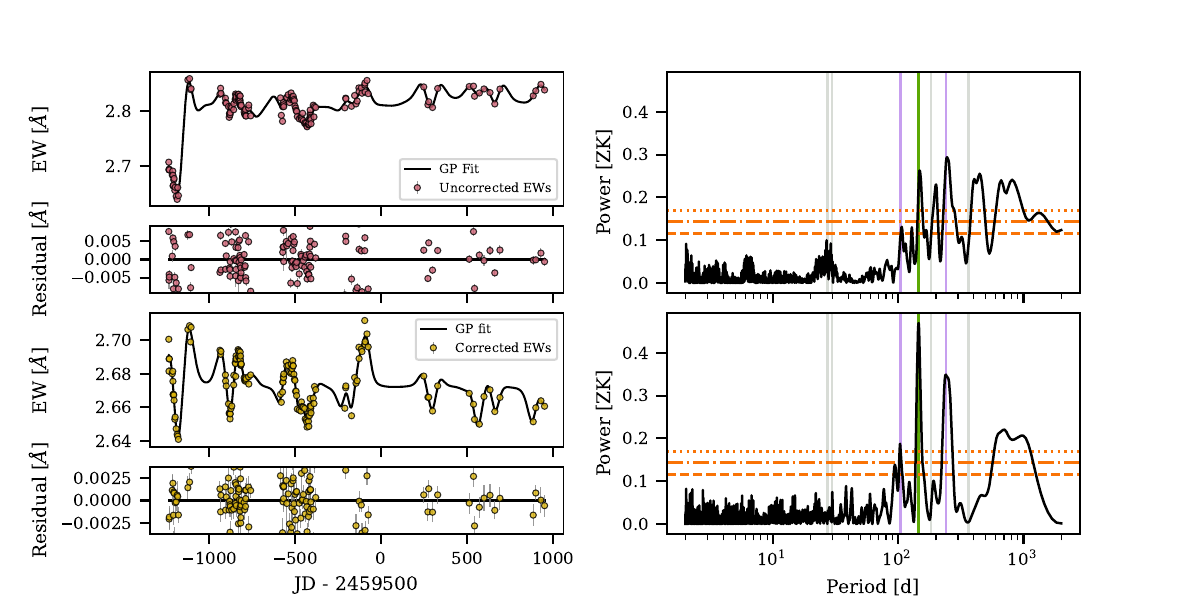}
\caption{Periodicity analysis for GJ 699. Summed EWs are fitted with the median hyper-parameters values in the GP posterior distribution on the left. The GLS periodogram is shown on the right. Uncorrected EWs are used on the top, and corrected EWs are used on the bottom. The 10\%, 1\%, and 0.1\% FAP levels are plotted in orange. Plotted in green is the literature stellar rotation period, in lavender are the 1-year sampling aliases, and in gray are systematic yearly and lunar periods.
\label{fig:gj_699}}
\end{figure*}

We find in the periodogram of uncorrected data (Figure~\ref{fig:gj_699}) strong peaks well below the 0.1\% level at the stellar rotation period (145 d) and one of its 1-year sampling aliases (240 d); the alias notably presents at stronger power than the rotation period itself. There are additional peaks near the 1-year period as well as half of that below the 0.1\% FAP level, as well as some longer term activity beyond the scale of stellar rotation. The $\sim$145 d peak is amplified two-fold in the periodogram of corrected data, and emerges as the dominant peak over its alias. Power can also be seen below the 0.1\% FAP level for the other 1-year sampling alias ($\sim$104 d) of the stellar rotation period. Longer periods are again visible, and no strong peaks are observed at the yearly periods.

The posterior distribution of the GP rotation period hyperparameter is largely unchanged upon using the corrected data, moving from a value of $150^{+13}_{-17}$ days to a slightly more constrained $152^{+9}_{-17}$ day distribution. Although both median values are greater than the periodogram peak of 145 d, the variation is well within uncertainty. Moreover, due to differences in statistical methodology between the GLS periodogram and GP regression, the rotation period measurement is not necessarily expected to be identical. The GP models of both the uncorrected and corrected data are favored significantly to a flat line (Table~\ref{tab:posterior}), with the uncorrected model exhibiting the stronger preference. This likely reflects the fact that our correction takes out a significant offset between observing seasons present in the uncorrected time series.

\subsubsection{Teegarden's Star}
\label{sec:teegarden}

Teegarden's star was found to have a rotation period of $99.6 \pm 1.4 $ d in the previous HPF study with the KI line \citep{terrien_2021}. Its rotation period has also been independently measured in recent years as 96.20 d \citep{lafarga_2021} and $98.05 \pm 1.30$ d \citep{kemmer_2025} with CARMENES spectroscopic data.

\begin{figure*}[htbp]
\includegraphics[width=\linewidth]{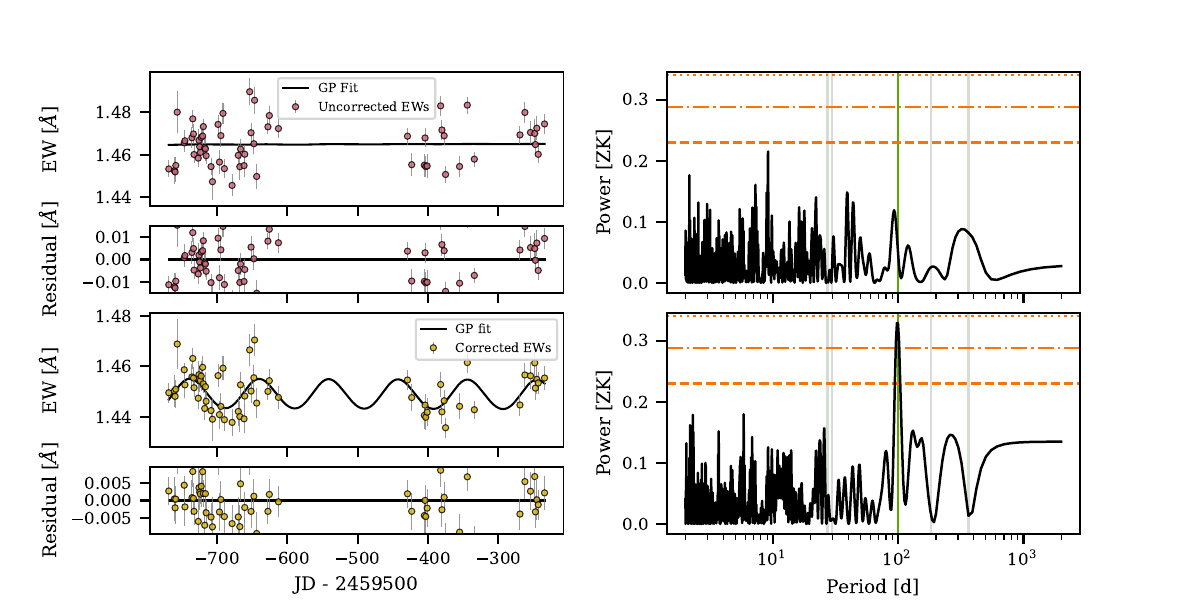}
\caption{Same as in Figure~\ref{fig:gj_699}, but for Teegarden's star. The green line denotes a period of 98 days, in agreement with the literature values of the stellar rotation period.
\label{fig:teegarden}}
\end{figure*}

The periodogram with uncorrected data does not show power at or near the literature rotation period, and does not have a signal above the 10\% FAP (Figure~\ref{fig:teegarden}). Application of the ratio correction resolves a strong, isolated signal with less than 1\% FAP at $98$ d, consistent with the previous rotation measurements. The GP period hyper-parameter changes from $97^{+16}_{-14}$ days to $99 \pm 2$ days with corrected data (Table~\ref{tab:posterior}), consistent with both the literature and GLS periodogram peak, and significantly more constrained than the distribution for uncorrected data. Moreover, the GP model is better behaved, particularly with respect to the posterior correlations (Figure~\ref{fig:corner_GJ_699_teegarden}). The GP fit of uncorrected data with hyper-parameters taken from the posterior distributions is consistent with a flat line, whereas the corrected fit is comparable to the extent of EW variability.

The GP models of both the uncorrected and corrected datasets are disfavored relative to a flat line (Table~\ref{tab:posterior}), the former significantly so ($\text{BF}\sim 6.3$) and the latter not at a significant level ($\text{BF} \sim 0.8$). The inconclusiveness of the correction is not surprising since, due to inconsistent sampling of Teegarden's Star, the baseline comprises only two observing seasons, and contains a relatively small number of observations compared to the other targets. This is consistent with the unconstrained exponential scale length term $\eta_2$ exhibited in the GP models. We note that the GP fit is consistent with the best-fit sinusoid from \texttt{GLS}, such that it may be more appropriate to implement only the traditional GLS analysis on the target.

\subsubsection{Ross 128}
\label{sec:ross_128}

The rotation period of Ross 128 has been measured with photometric methods on numerous occasions. There exists two clusters of the rotation period measurement, with measurements of more rapid rotation periods of 105.0, 112.83, and 121 d periods \citep{shan2024, stelzer2016path, bonfils_temperate_2018}, as well as measurements of slower periods of $163 \pm 3$ and $165 \pm 0.8$ d \citep{diez_alonso_2019, mascareno_magnetic_2016}. We note that these clusters may be 1-year sampling aliases of each other. A spectroscopic-derived rotation period measurement has thus far not been recorded despite various efforts \citep[e.g.,][]{fouque_2023, kemmer_2025}.

\begin{figure*}[htbp]
\includegraphics[width=\linewidth]{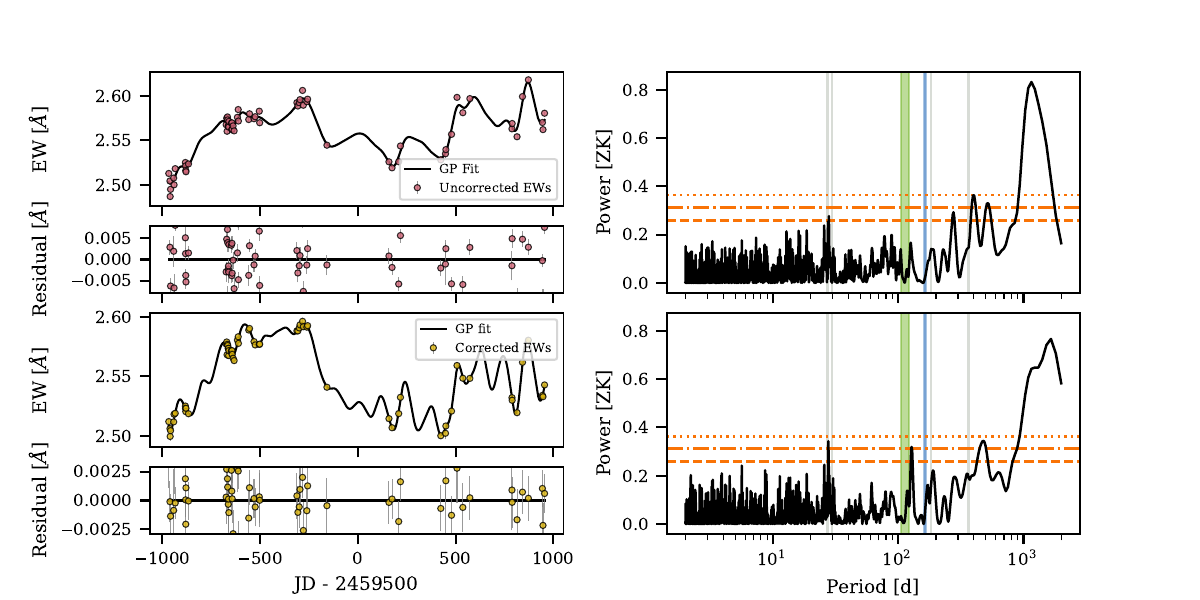}
\caption{Same as in Figure~\ref{fig:gj_699}, but for Ross 128. Plotted in green and blue are two literature clusters of rotation periods, and in gray are systematic yearly and lunar periods.}
\label{fig:ross_128}
\end{figure*}

A periodogram analysis of the uncorrected summed EWs reveals a cluster of peaks in the $\sim$ 250 -- 600 d range, as well as a longer peak of $1157$ days (Figure~\ref{fig:ross_128}). With corrected data, we find a peak at $128$ d at the $\sim$1\% FAP level, as well as the lunar sidereal period (27.3 d). Longer periods of 480 and 1655 days are also found, beyond the expected scale of the rotation period. Inferring the rotation period from the GLS periodogram as 128 days, we find that the GP period distribution changes from $129 \pm 13$ with uncorrected data to a slightly more constrained $130^{+10}_{-11}$ with corrected data. The GP models of both the uncorrected and corrected datasets are significantly preferred to the flat line model (Table~\ref{tab:posterior}), with the corrected model exhibiting a stronger preference.

Although these measurements do not fall cleanly within either of the literature clusters, we argue that they may be seen as consistent with the shorter cluster given the differences between photometric and spectroscopic data, as well as the inherent variations in periodic measurements imposed by quasi-periodic star-spot decay and differential rotation in slowly-rotating M Dwarfs \citep[e.g.,][]{robertson2026}. The 1655 day ($\sim$4.5 yr) periodicity, which is clearly visible in the corrected EW time series, is somewhat consistent with a 1956 day ($\sim$5.2 yr) signal previously observed in Ross 128 $S_K$ data which was interpreted as a possible activity cycle \citep{bustos_ross_2019}. Although the two periods are degenerate by nearly a year, most of the dataset used in \citealt{bustos_ross_2019} was taken $\gtrsim$ 5 years before ours, and magnetic cycle lengths are known to evolve over time at the year scale \citep[e.g.,][]{olah2009}.

\subsubsection{GJ 1093}
\label{sec:gj_1093}

The authors of \citealt{kaminski_2025} applied a GP to photometric GJ 1093 data informed by a clustering algorithm on CARMENES spectroscopic activity indicators to derive a bimodal period distribution with candidates $101.9\pm 5.0$ d and $119.0 \pm 7.2$ d. The shorter period was slightly favored, but at a marginal level, and hence the rotation period was reported as $110^{+16}_{-13}$ d to encompass both candidates. This was the first measurement of the rotation period of GJ 1093.

\begin{figure*}[htbp]
\includegraphics[width=\linewidth]{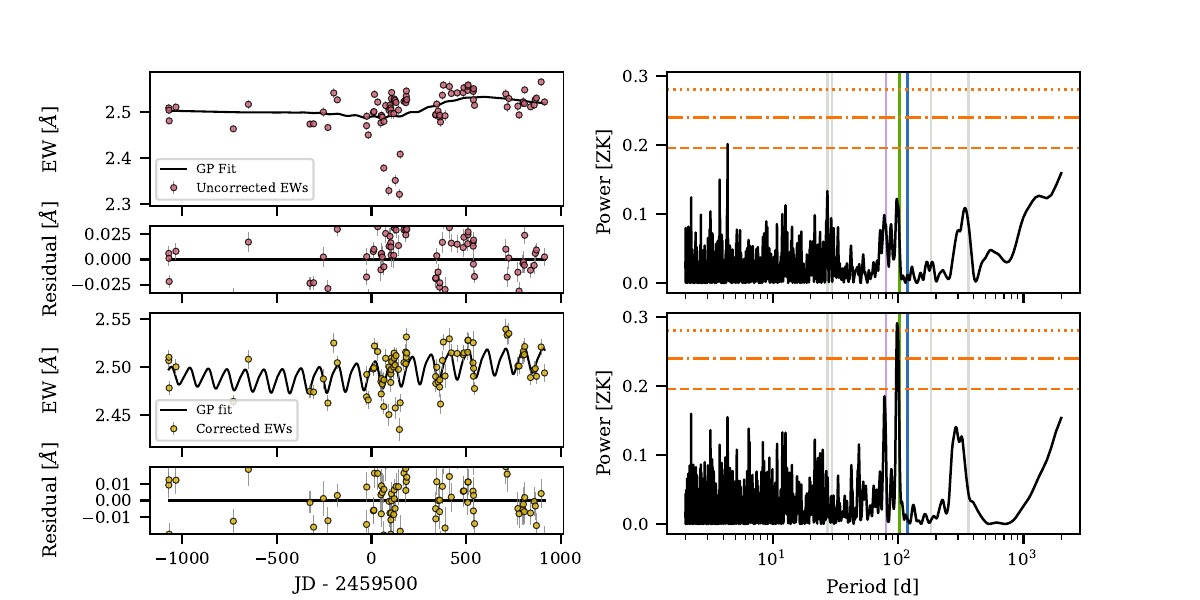}
\caption{Same as in Figure~\ref{fig:gj_699}, but for GJ 1093. Plotted in green and blue are the two stellar rotation period candidates identified by \citealt{kaminski_2025}. The lavender line denotes the 1-year sampling alias of the shorter signal, and the grey lines denote systematic yearly and lunar periods.
\label{fig:gj_1093}}
\end{figure*}

We do not find periodicity at a significant level near the reported rotation period in the periodogram analysis of the uncorrected data (Figure~\ref{fig:gj_1093}). The strongest peak is at 4.34 d, at slightly less than 10\% FAP. When using the corrected data, we resolve a strong peak of $98$ d below the 0.1\% FAP level. The one-year sampling alias is visible as the second strongest peak in the periodogram, at just above the 10\% FAP level. No power is observed near the 119 d signal observed by \citealt{kaminski_2025}.

In the GP analysis, we find significant improvement in the constraint of the rotation term, from $95 \pm 15$ days for uncorrected data to $99^{+3}_{-1}$ days for corrected data. The GP fit of uncorrected data with hyper-parameters taken from the posterior distribution suffers from a low amplitude (Figure~\ref{fig:gj_1093}), while the fit with corrected data presents an amplitude much more in-line with the scale of oscillations observed in the data. The posterior correlations and distributions are in general better behaved with the corrected data (Figure~\ref{fig:corner_Ross_128_GJ_1093}). The GP model of the uncorrected dataset is significantly disfavored relative to the flat line (Table~\ref{tab:posterior}; ($\text{BF} \sim 8.2$) while the model of the corrected dataset is favored relative to the flat line at about the significant level ($\text{BF} \sim -4.6$). In summary, our results indicate a preference for the shorter rotation period candidate of $101.9 \pm 5.0$ days, with a significant improvement in the detection using corrected data.

\subsubsection{Other Targets}
\label{sec:other_targets}

We find a GLS peak for GJ 725 A at 112 days in both the uncorrected and corrected periodograms (Figure~\ref{fig:gj_725_a}), which can be seen as somewhat consistent with the $103.1 \pm 6.1$ and $103.5^{+4.6}_{-5.1}$ rotation periods measured with SPIROU \citep{donati_magnetic_2023, fouque_2023}. However, the peak is not definitive and with only 27 observations, we do not perform a GP analysis.

We do not find evidence for strong power at or near the literature rotation period of $56.15 \pm 0.27$ days \citep{diaz_sophie_2019} for GJ 411 in either the uncorrected or corrected periodograms (Figure~\ref{fig:gj_411}), although we do identify periodicity below the 0.1\% FAP level at $470 \pm 10$ days, in agreement with the $471^{+41}_{-40}$ day period identified in \citealt{fouque_2023}, as well as at $\sim$310 days and a longer-term signal of 1525 days with the corrected data. As the authors themselves indicate, a rotation period of such length is not consistent with known mechanisms of stellar angular momentum loss, and may instead reflect a longer-term activity process such as a magnetic cycle.

We do not find any strong peaks in the periodogram spectrum for AD Leo (Figure~\ref{fig:ad_leo}) which we can associate with its known rotation period. AD Leo is a rapid rotator with a rotation period of $2.2399 \pm 0.0006$ \citep{morin_2008}, must quicker than the other targets in our dataset. The combination of a short rotation period and low $v \sin i$ has prompted previous studies to conclude that AD Leo is viewed close to pole-on \citep{morin_2008, 2012PASP..124..545H}; this may mean that active regions are less visible, leading to reduced EW variability. We find a peak at $\sim$124 days in both the uncorrected and corrected periodograms between 1\% and 10\% FAP. Both the uncorrected and corrected data show peaks between 400-500 days and at the baseline of the time series ($\sim$2000 days), with additional lunar peaks for uncorrected data.

\begin{deluxetable*}{rllll}[htbp]
\tablecaption{Priors and Posterior Distributions for GP fits. \label{tab:posterior}}
\tablehead{
\colhead{Parameter} &
\colhead{Prior} &
\colhead{Uncorrected Posterior} &
\colhead{Corrected Posterior} &
\colhead{Description}
}
\startdata
\multicolumn{5}{c}{\textit{GJ 699}} \\
\\
$\log_{10}\eta_1$ & $\mathcal{U}[-5, 1]$ & $-1.35^{+0.10}_{-0.07}$ & $-1.81^{+0.07}_{-0.06}$ & Amplitude \\
$\log_{10}\eta_2$ & $\mathcal{U}[0,5]$ & $1.9^{+0.5}_{-0.2}$  & $1.8^{+0.6}_{-0.3}$ & Exponential Scale Length \\
$\eta_3$ (d) & $\mathcal{N}[145, 15]$ & $150^{+13}_{-17}$ & $152^{+9}_{-17}$ & Periodic Term \\
$\log_{10}\eta_4$ &  $\mathcal{U}[-3,3]$ & $0.1^{+1.6}_{-0.2}$ & $-0.1^{+1.9}_{-0.2}$ & Periodic Characteristic Length \\
$\sigma$ (\AA) & $\mathcal{U}[0,1]$ & $0.0074^{+0.0006}_{-0.0005}$ & $0.003 \pm 0.0003$ & Instrumental Jitter \\
$\gamma$ (\AA) & $\mathcal{U}[\overline{\mathrm{EW}}-1, \overline{\mathrm{EW}}+1]$ & $2.81 \pm 0.01$ & $2.672 \pm 0.004$ & Offset \\
\hline
$\Delta \mathrm{BIC}$ & \nodata & -429.5 & -323.6 & BIC relative to flat line \\
\\
\multicolumn{5}{c}{\textit{Teegarden's Star}} \\
\\
$\log_{10}\eta_1$ & $\mathcal{U}[-5, 1]$ & $-3 \pm 1$ & $-1.7^{+0.9}_{-0.6}$ & Amplitude \\
$\log_{10}\eta_2$ & $\mathcal{U}[0,5]$ & $2 \pm 2$  & $4.1^{+0.6}_{-0.9}$ & Exponential Scale Length \\
$\eta_3$ (d) & $\mathcal{N}[98, 15]$ & $97^{+16}_{-14}$ & $99 \pm 2$ & Periodic Term \\
$\log_{10}\eta_4$ &  $\mathcal{U}[-3,3]$ & $0 \pm 2$ & $-0.4^{+0.9}_{-0.7}$ & Periodic Characteristic Length \\
$\sigma$ (\AA) & $\mathcal{U}[0,1]$ & $0.008^{+0.001}_{-0.002}$ & $0.004 \pm 0.001$ & Instrumental Jitter \\
$\gamma$ (\AA) & $\mathcal{U}[\overline{\mathrm{EW}}-1, \overline{\mathrm{EW}}+1]$ & $1.465 \pm 0.002$ & $1.45 \pm 0.03$ & Offset \\
\hline
$\Delta \mathrm{BIC}$ & \nodata & 12.6 & 1.6 & BIC relative to flat line \\
\\
\multicolumn{5}{c}{\textit{Ross 128}} \\
\\
$\log_{10}\eta_1$ & $\mathcal{U}[-5, 1]$ & $-1.51^{+0.11}_{-0.08}$ & $-1.51^{+0.10}_{-0.08}$ & Amplitude \\
$\log_{10}\eta_2$ & $\mathcal{U}[0,5]$ & $2.0 \pm 0.3$  & $2.2^{+0.1}_{-0.4}$ & Exponential Scale Length \\
$\eta_3$ (d) & $\mathcal{N}[128, 15]$ & $129 \pm 13$ & $130^{+10}_{-11}$ & Periodic Term \\
$\log_{10}\eta_4$ &  $\mathcal{U}[-3,3]$ & $0.3^{+1.4}_{-0.2}$ & $0.0^{+0.2}_{-0.1}$ & Periodic Characteristic Length \\
$\sigma$ (\AA) & $\mathcal{U}[0,1]$ & $0.0060^{+0.0012}_{-0.0009}$ & $0.0016 \pm 0.0007$ & Instrumental Jitter \\
$\gamma$ (\AA) & $\mathcal{U}[\overline{\mathrm{EW}}-1, \overline{\mathrm{EW}}+1]$ & $2.56 \pm 0.01$ & $2.55 \pm 0.01$ & Offset \\
\hline
$\Delta \mathrm{BIC}$ & \nodata & -104.9 & -162.4 & BIC relative to flat line \\
\\
\multicolumn{5}{c}{\textit{GJ 1093}} \\
\\
$\log_{10}\eta_1$ & $\mathcal{U}[-5, 1]$ & $-1.7^{+0.3}_{-1.1}$ & $-1.7^{+0.9}_{-0.2}$ & Amplitude \\
$\log_{10}\eta_2$ & $\mathcal{U}[0,5]$ & $2.5^{+0.9}_{-1.1}$  & $3.1^{+1.2}_{-0.5}$ & Exponential Scale Length \\
$\eta_3$ (d) & $\mathcal{N}[98, 15]$ & $95 \pm 15$ & $99^{+3}_{-1}$ & Periodic Term \\
$\log_{10}\eta_4$ &  $\mathcal{U}[-3,3]$ & $0.6^{+1.6}_{-1.2}$ & $0.0^{+0.9}_{-0.4}$ & Periodic Characteristic Length \\
$\sigma$ (\AA) & $\mathcal{U}[0,1]$ & $0.040 \pm 0.005$ & $0.013 \pm 0.002$ & Instrumental Jitter \\
$\gamma$ (\AA) & $\mathcal{U}[\overline{\mathrm{EW}}-1, \overline{\mathrm{EW}}+1]$ & $2.51 \pm 0.01$ & $2.50^{+0.03}_{-0.02}$ & Offset \\
\hline
$\Delta \mathrm{BIC}$ & \nodata & 16.4 & -9.3 & BIC relative to flat line \\
\enddata
\tablenotetext{}{\textbf{Notes:}
$\mathcal{U}[a,b]$ denotes a uniform prior over the interval $[a,b]$. $\mathcal{N}[a,b]$ denotes a gaussian prior with center $a$ and width $b$. The parameters $\eta_1$, $\eta_2$, and $\eta_4$ are sampled in log space. $\eta_1$ has units of \AA, $\eta_2$ has units of days, and $\eta_4$ is dimensionless. We use for $\gamma$ a uniform prior of width 2 \AA~centered at the mean value for uncorrected and corrected data, such that the numerical definition is slightly different between the two. A negative $\Delta \text{BIC}$ indicates a preference for the GP model over the flat line model.
}
\end{deluxetable*}

\subsection{Ratio Over Time in GJ 699 and GJ 411}
\label{sec:throughput_ratio}

\subsubsection{Long-Term Variations}
\label{sec:long_variations}

\begin{figure*}[htbp]
\includegraphics[width=\linewidth]{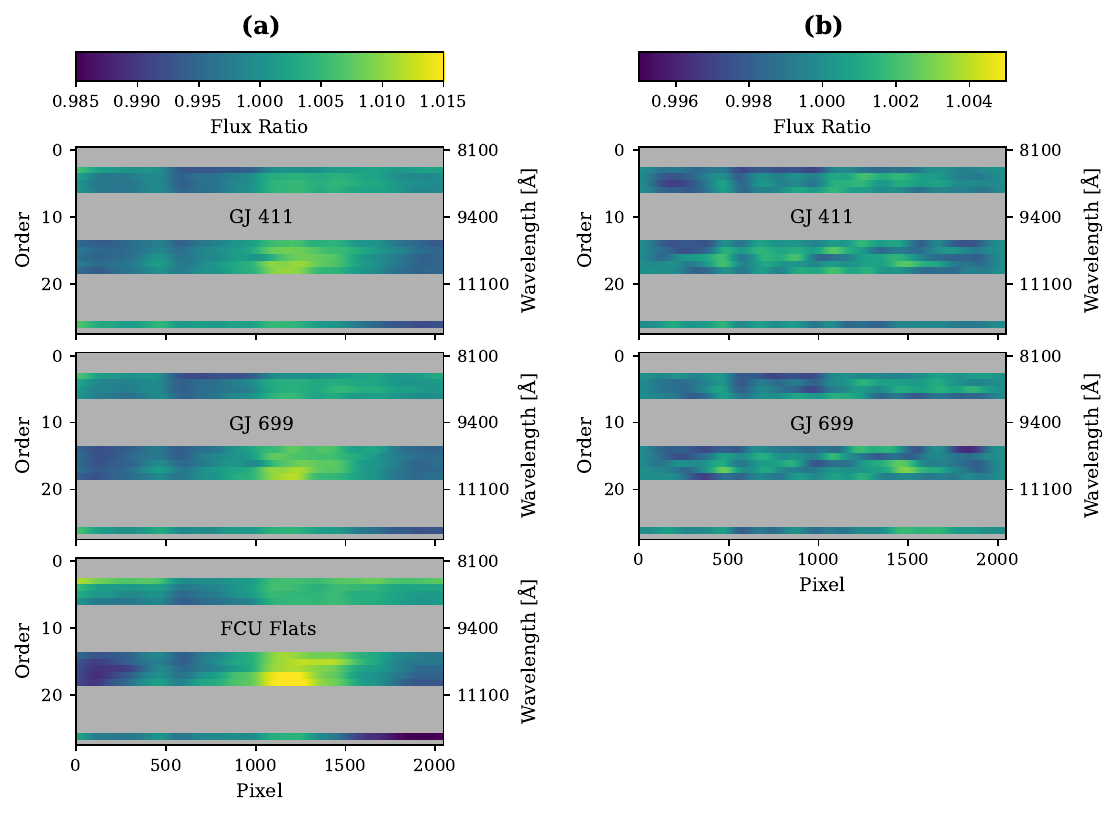}
\caption{\textbf{(a)} Smoothed flux ratios between 2019 and 2022. Spectra are de-blazed with the 2018 September 18 Alpha Bright flat and averaged across the observing season common to GJ 411 and GJ 699 (our stars with the highest cadence of observation) in each respective year before the ratio and smoothing process. Also shown is the intensity ratio of FCU flats performed in the same manner. Echelle order indices (comprising physical orders 75-48) with strong telluric contamination are grayed out. Color corresponds to a flux ratio value derived from the color bar. \textbf{(b)} Smoothed flux ratios between 2019 and 2022 de-blazed with FCU flats matched to the date of observation.
\label{fig:optimal_imshow}}
\end{figure*}

We found significant variation in the flux ratios of spectra taken between 2019 and 2022 (the span of the optimal era) and deblazed with the Alpha Bright flat. The ratios from both GJ 411 and GJ 699 showed chromatic variations up to the $\sim$1$\%$ level within telluric-free orders (see Figure~\ref{fig:optimal_imshow} (a)). The chromatic structure in the ratios is consistent across the two stars and matches well with the intensity ratio of FCU flats corresponding to the same temporal range, consistent with an instrumental origin. Moreover, the variations are dominated by vertical banding that is clearly correlated across neighboring orders, consistent with systematic detector effects that have been observed during this era. Specifically, these effects relate to drifts among the four detector readout channels \citep[e.g., the vertical banding pattern]{terrien_channels} and systematic shifts at the boundaries of an epoxy bubble on the detector (Parts et al., \textit{in prep.}). 

Deblazing our spectra with FCU flats matched to the day of observation suppresses the long-term chromatic structure to the $\sim$0.3$\%$ level (see Figure~\ref{fig:optimal_imshow} (b))(Section~\ref{sec:ew_precision}). However, spatially correlated structure between the stars and across neighboring orders persists at a lower level. Our use of matched flats in the optimal extraction era does not completely remove the (likely detector-dominated) long-term ratio variation.

We also examined the long-term ratio variations calculated with data from 2023 and later (the flat-relative optimal era), and found no evidence of similar spatially correlated structure, consistent with the absence of seasonal offsets observed in the EWs during this era. This suggests that a readout system upgrade in 2022 has suppressed the (likely detector-driven) long-term ratio variations we observed in the optimal era.

Although the detector is implicated in much of the systematic behavior we observe, we note that this does not rule out systematics resulting from the telescope and spectrograph optics. In particular, the HET has a highly variable pupil \citep[e.g.,][]{kanodia_2021}, changes in which may couple to chromatic behaviors downstream. Furthermore, thermomechanical changes in the lamp optics or fiber runs (input changes, changing bend configuration, etc.) could result in throughput changes that contribute to the effects we observe. The dataset examined here has little diagnostic power for these potential causes, so a detailed attribution is beyond the scope of this work.

\subsubsection{Short-term variations}
\begin{figure*}[htbp]
\includegraphics[width=\linewidth]{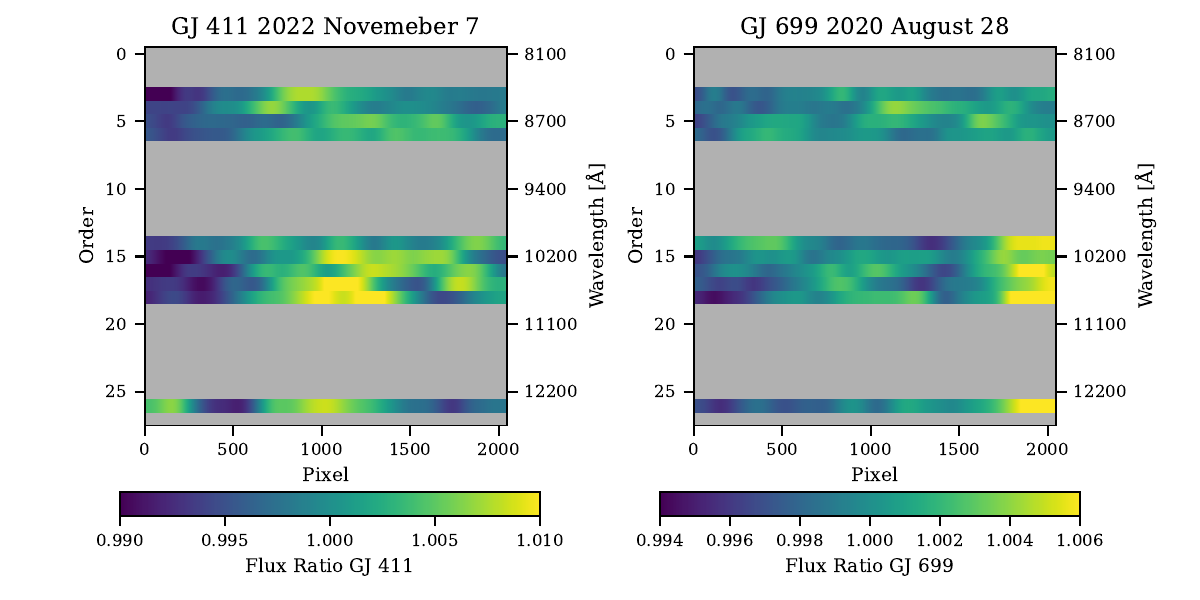}
\caption{Examples of spectral ratios formed across a single series of exposures for both GJ 411 (left) and GJ 699 (right), our stars with the highest cadence. For each example, the ratio is taken between the first and last exposure, which are taken $\sim$1 hour apart. Echelle order indices (comprising physical orders 75-48) with strong telluric contamination are grayed out.
\label{fig:optimal_imshow_over_day}}
\end{figure*}

We also examined the evolution of the ratios over the short term ($\sim$1 hour), in order to understand the context of the behavior seen in, e.g., Figure~\ref{fig:short_scale_variations}. This short term evolution varies from day to day and star to star, and two examples of the ratios (formed from the first and last in an $\sim$hour-long series of exposures) are shown in Figure~\ref{fig:optimal_imshow_over_day}. These show that there is again spatially correlated structure, which could arise from the detector array.

\section{Conclusion}
\label{sec:conclusion}

We present a straightforward post-processing method which successfully identifies and removes low-frequency instrumental throughput variations in spectra at the parts-per-thousand level. Our method significantly improves the precision of line strength measurements, with uncertainty approaching the level expected from pipeline-reported uncertainties. Using our ratio correction method, we recover the literature stellar rotation periods for GJ 699 and Teegarden's Star. We moreover provide the first spectroscopic rotation period measurement for Ross 128, finding it to be in general agreement with the photometric literature, and resolve a degeneracy in the literature stellar rotation period of GJ 1093 with our measurement. These determinations are made either possible or substantially more significant by the introduction of our method.

Although this particular manifestation of throughput drifts for HPF can be mitigated, the specific physical origin of the drifts remains unclear. However, we documented consistencies in the spatial structure (i.e., in the focal plane) of the drifts which could be consistent with detector-related effects. Potential contributions from other sources, such as systematic effects related to subtle environmental or illumination changes in the telescope or spectrograph optics, are difficult to probe with our limited and fixed dataset, so this is beyond the scope of this work.

Our findings emphasize the importance of careful treatment of the ``continuum" even in spectra obtained with highly stabilized Doppler spectrometer systems. Our computationally simple approach is effective for extracting high-precision activity metrics in Doppler spectroscopic monitoring with HPF.

\section*{Acknowledgements}

These results are based on observations obtained with the Habitable-zone Planet Finder Spectrograph on the Hobby-Eberly Telescope (HET). The HET is a joint project of the University of Texas at Austin, the Pennsylvania State University, Ludwig-Maximilians-Universitat Munchen, and Georg-August Universitat Gottingen. The HET is named in honor of its principal benefactors, William P. Hobby and Robert E. Eberly. The HET collaboration acknowledges the support and resources from the Texas Advanced Computing Center. We thank the resident astronomers and telescope operators at the HET for the skillful execution of our observations with HPF. RA and RCT acknowledge support from NSF grant AST-2108569. SM and PR acknowledge support from NASA through the Exoplanet (XRP) research program grant 80NSSC24K0155. SM and PR are part of NASA's CHAMPs team, supported by NASA under grant No. 80NSSC23K1399 issued through the Interdisciplinary Consortia for Astrobiology Research (ICAR) program.

This work has made use of the VALD database, operated at Uppsala University, the Institute of Astronomy RAS in Moscow, and the University of Vienna.

We would like to acknowledge that the HET is built on Indigenous land. Moreover, we would like to acknowledge and pay our respects to the Carrizo \& Comecrudo, Coahuiltecan, Caddo, Tonkawa, Comanche, Lipan Apache, Alabama-Coushatta, Kickapoo, Tigua Pueblo, and all the American Indian and Indigenous Peoples and communities who have been or have become a part of these lands and territories in Texas, here on Turtle Island.

The Center for Exoplanets and Habitable Worlds is supported by Penn State and its Eberly College of Science.

This work was performed for the Jet Propulsion Laboratory, California Institute of Technology, sponsored by the United States Government under the Prime Contract 80NM0018D0004 between Caltech and NASA.
 
This work was supported by the Kolenkow-Reitz Fellowship. RA and RCT are grateful for assistance from the computing staff at Carleton, including Bruce Duffy and Ryan Haaland.

{\large \textit{Facility}:} 10 m HET (HPF)

\software{
\texttt{astropy} \citep{astropy_2013, astropy_2018, astropy_2022},
\texttt{numpy} \citep{numpy_2011},
\texttt{matplotlib} \citep{matplotlib_2007},
\texttt{scipy} \citep{scipy_2020},
\texttt{pandas} \citep{pandas_2022},
\texttt{HxRGproc} \citep{ninan_2018},
\texttt{barycorpy} \citep{kanodia_2018},
\texttt{hpfspec} \citep{jones_2024},
\texttt{SpectRes} \citep{carnall_spectres_2017},
\texttt{GLS} \citep{gls_2009},
\texttt{RadVel} \citep{radvel},
\texttt{emcee} \citep{emcee}}.

\bibliography{bibliography}{}
\bibliographystyle{aasjournal}

\appendix
\onecolumngrid

\renewcommand{\thefigure}{A\arabic{figure}}
\setcounter{figure}{0}
\renewcommand{\thetable}{A\arabic{table}}
\setcounter{table}{0}

\section{Corner Plots}
\begin{figure*}[htbp]
    \centering
    \begin{tabular}{cc}
        \includegraphics[width=0.48\textwidth]{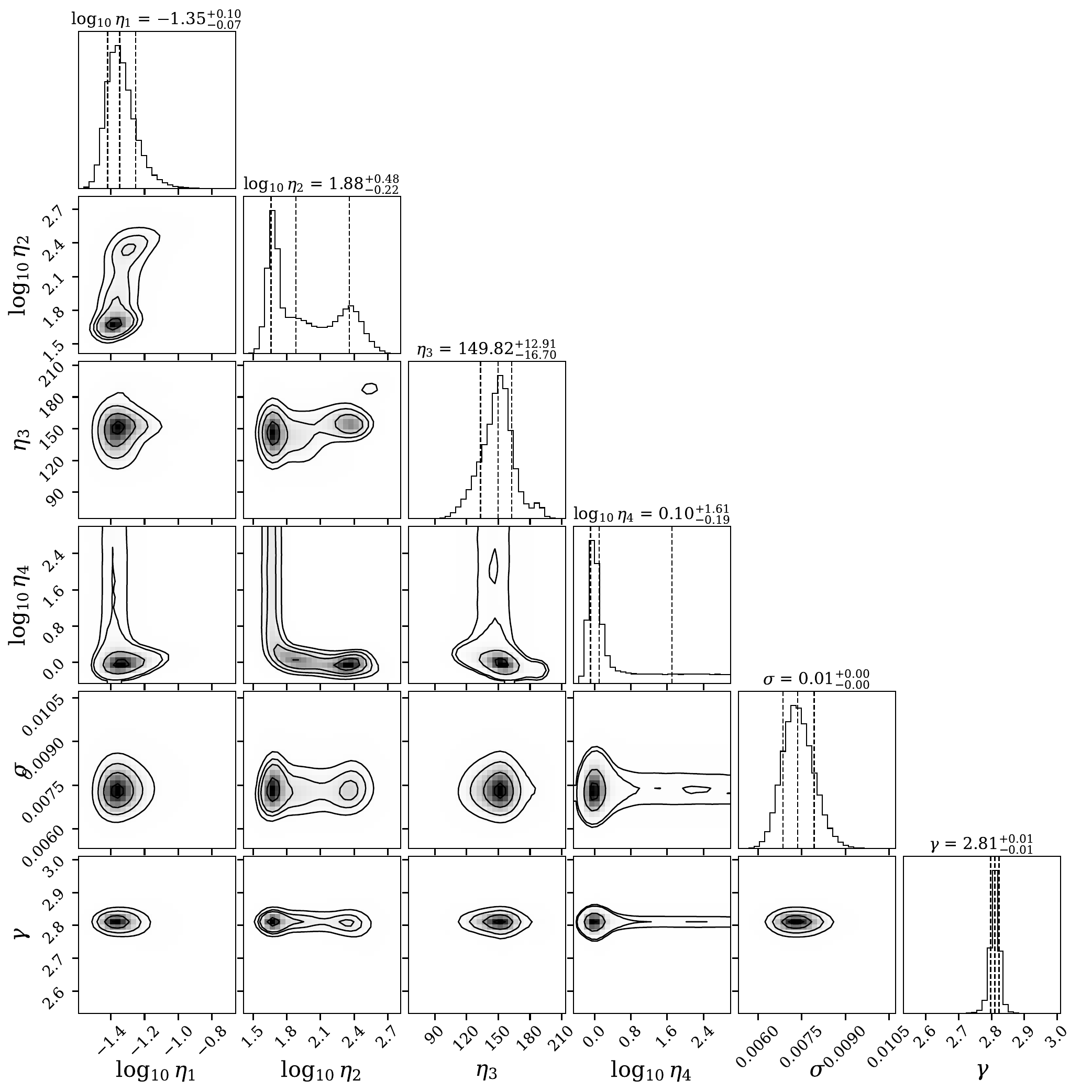} &
        \includegraphics[width=0.48\textwidth]{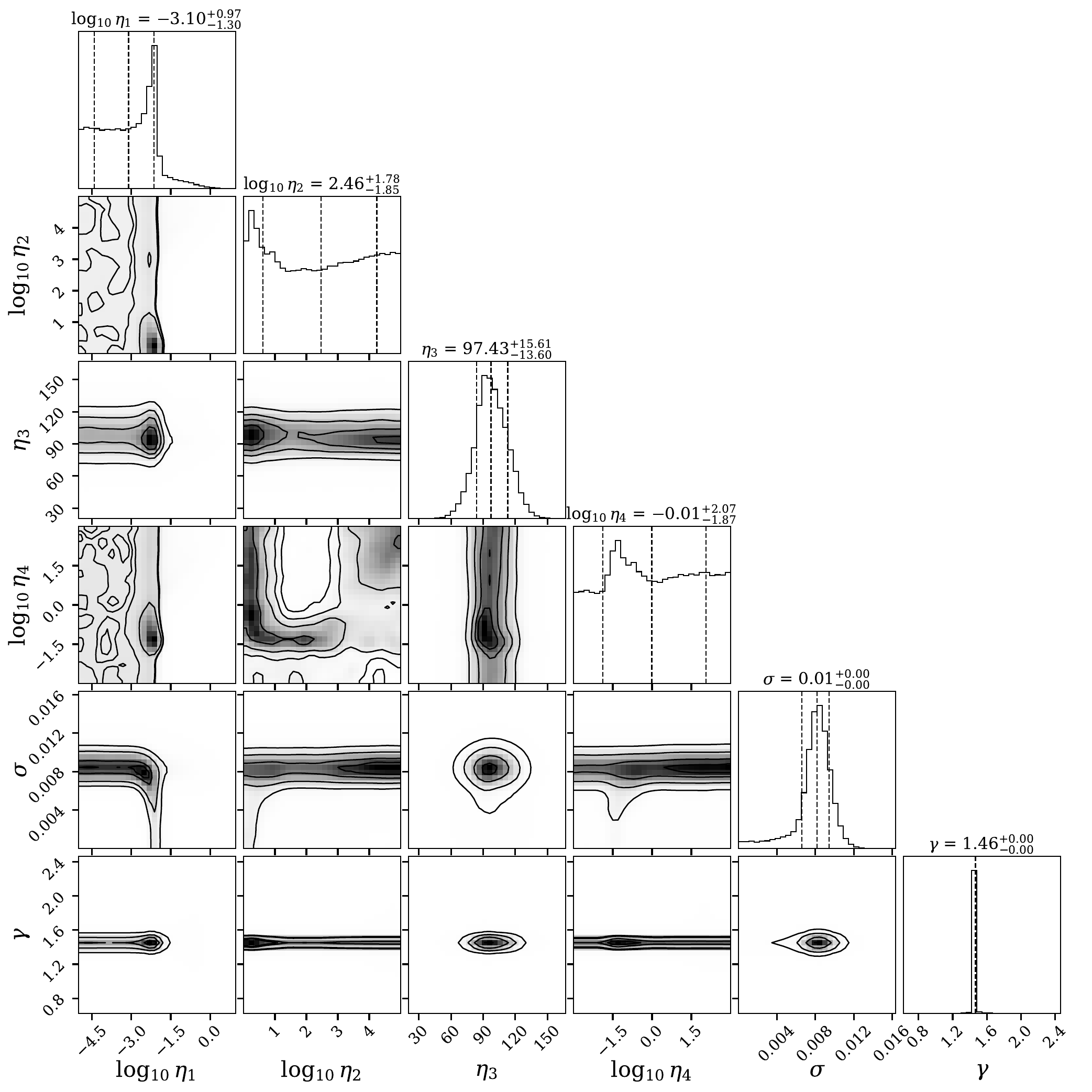} \\
        \includegraphics[width=0.48\textwidth]{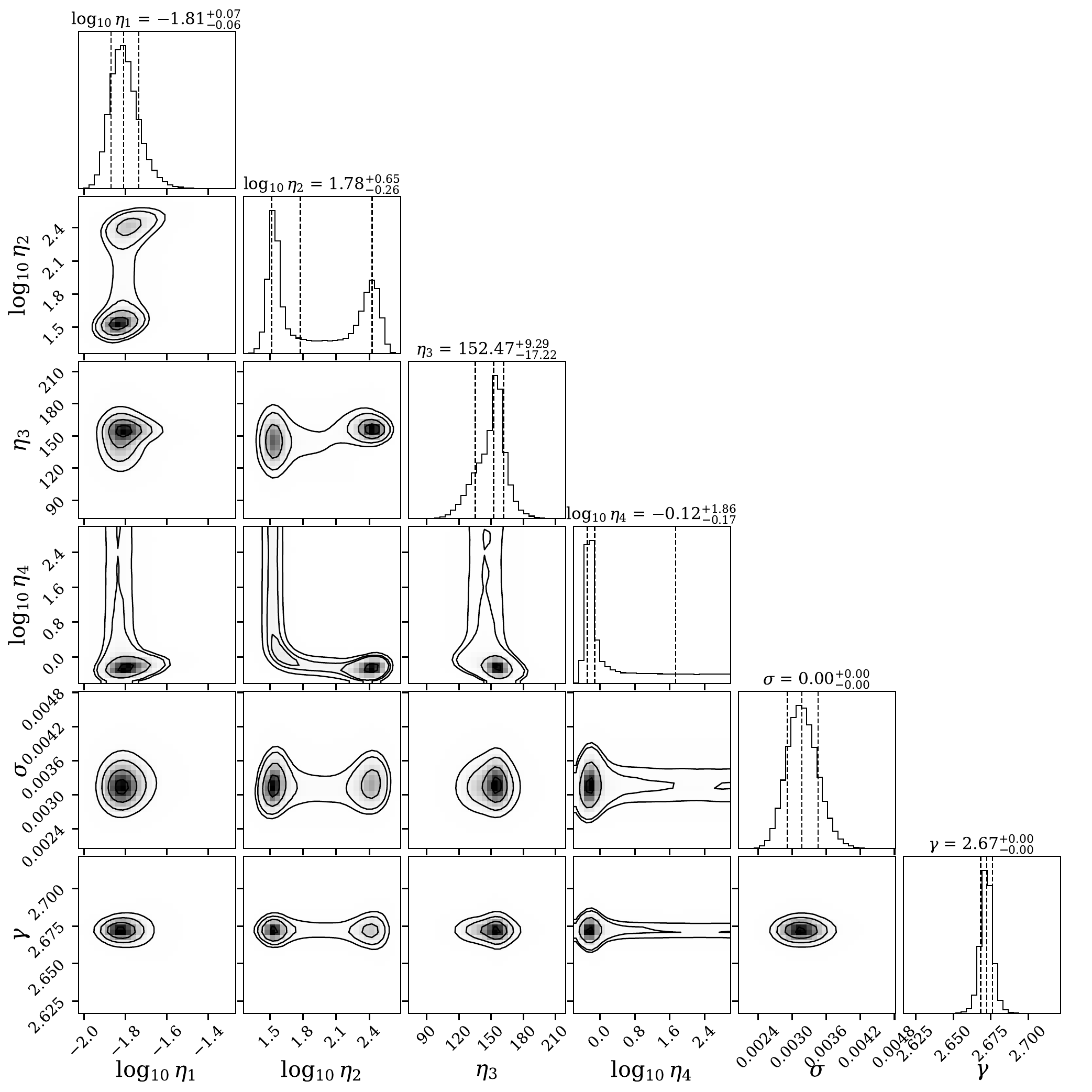} &
        \includegraphics[width=0.48\textwidth]{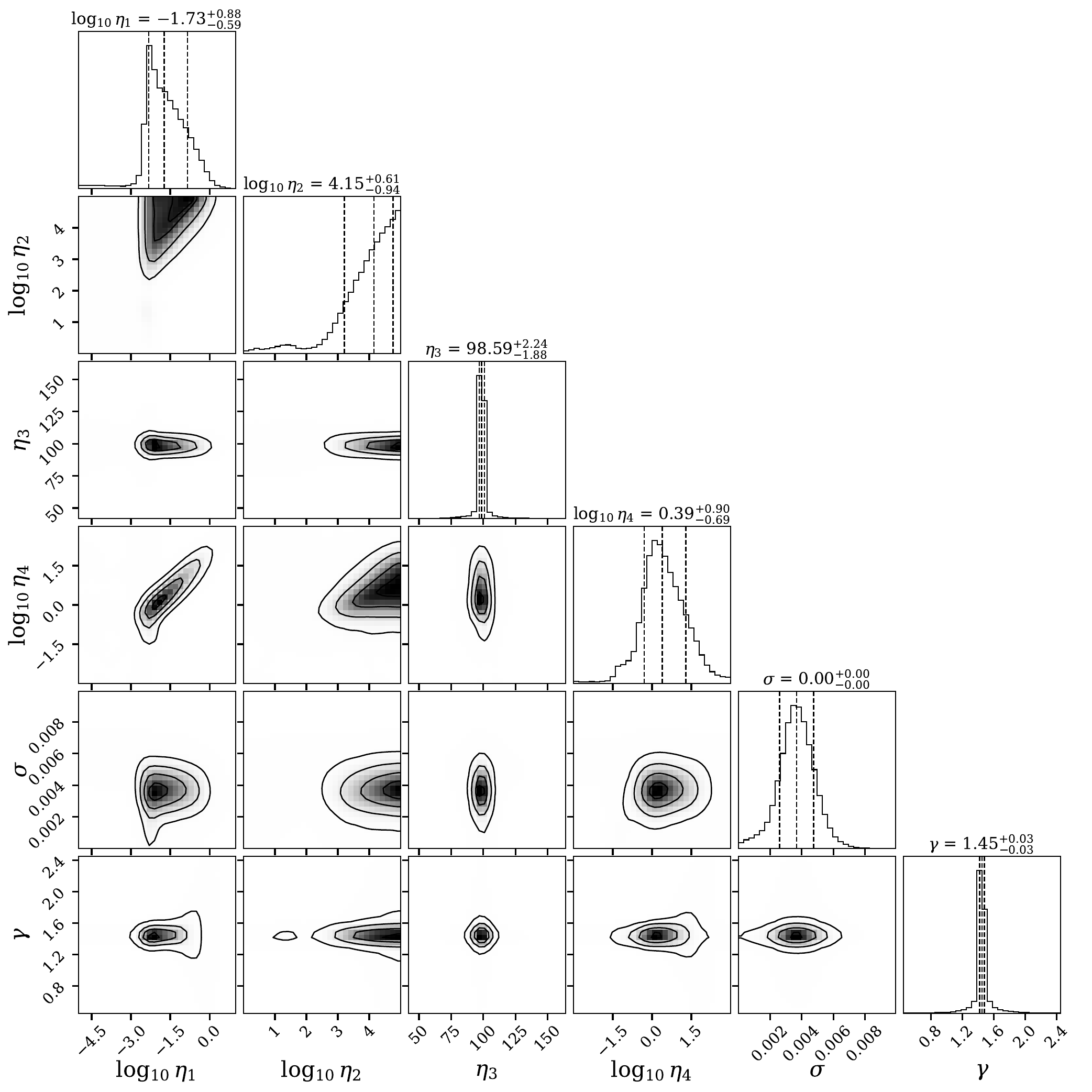}
    \end{tabular}
    \caption{Corner plots for GJ 699 (left) and Teegarden's Star (right). Uncorrected data is used on top, and corrected data is used on bottom.}
    \label{fig:corner_GJ_699_teegarden}
\end{figure*}

\begin{figure*}[htbp]
    \centering
    \begin{tabular}{cc}
        \includegraphics[width=0.48\textwidth]{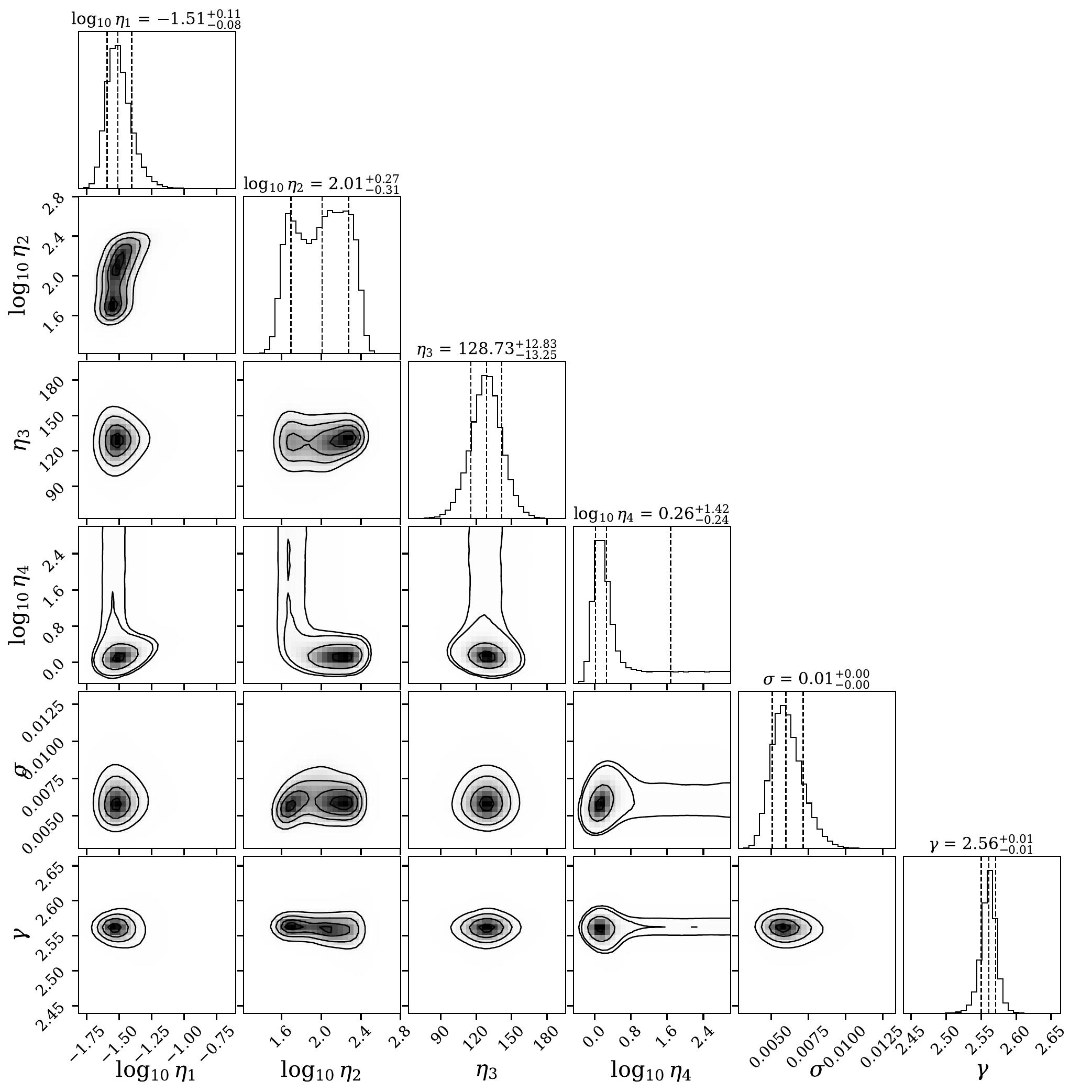} &
        \includegraphics[width=0.48\textwidth]{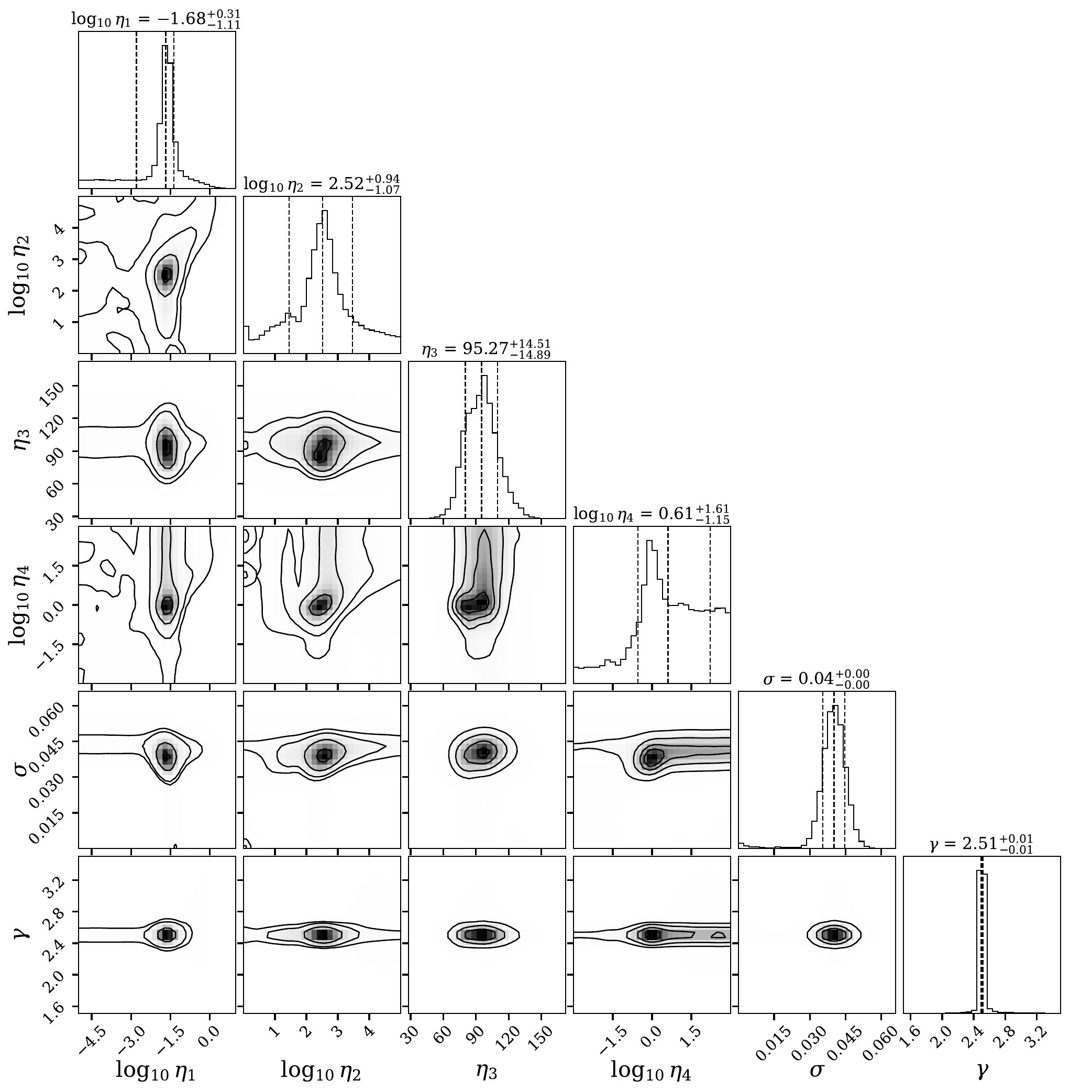} \\
        \includegraphics[width=0.48\textwidth]{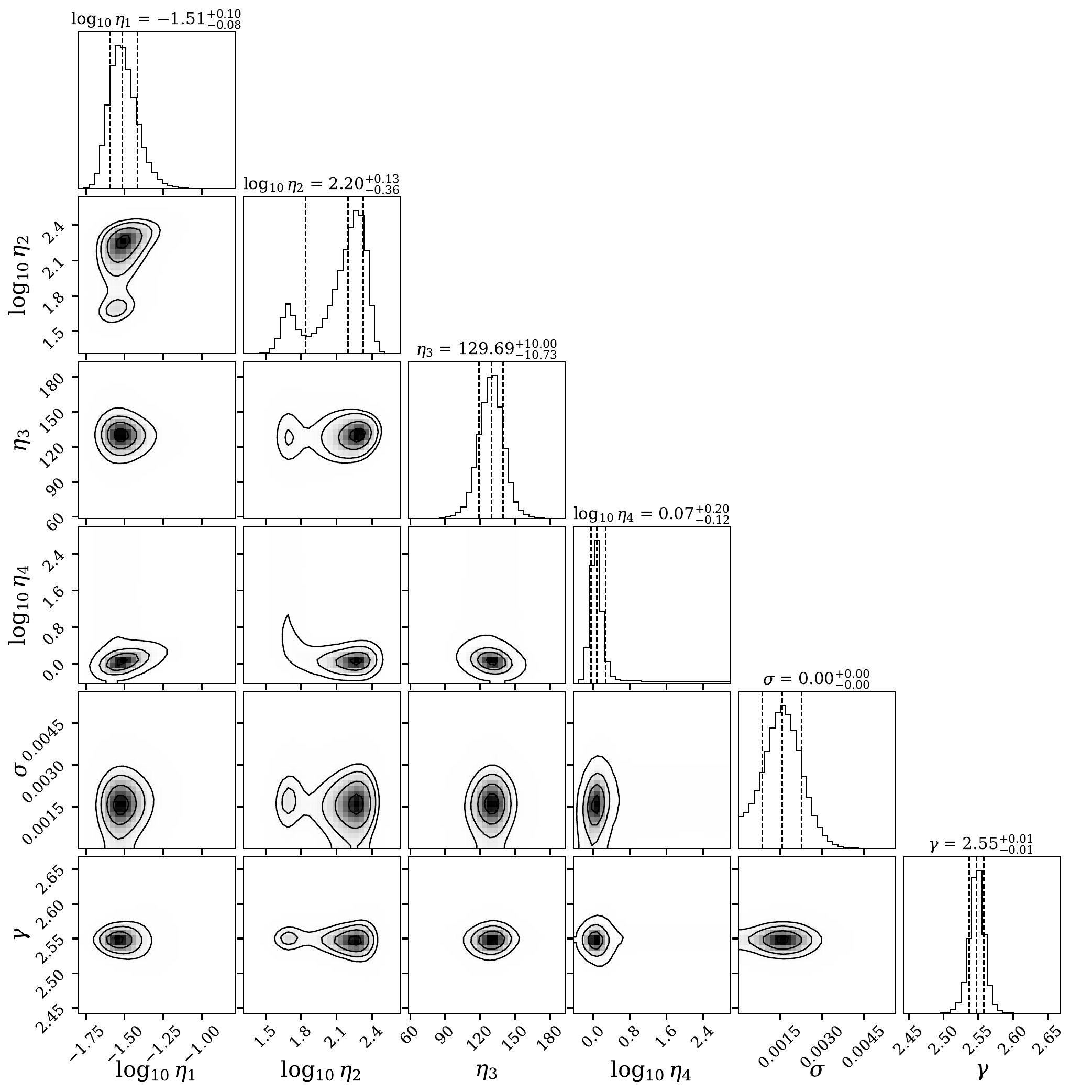} &
        \includegraphics[width=0.48\textwidth]{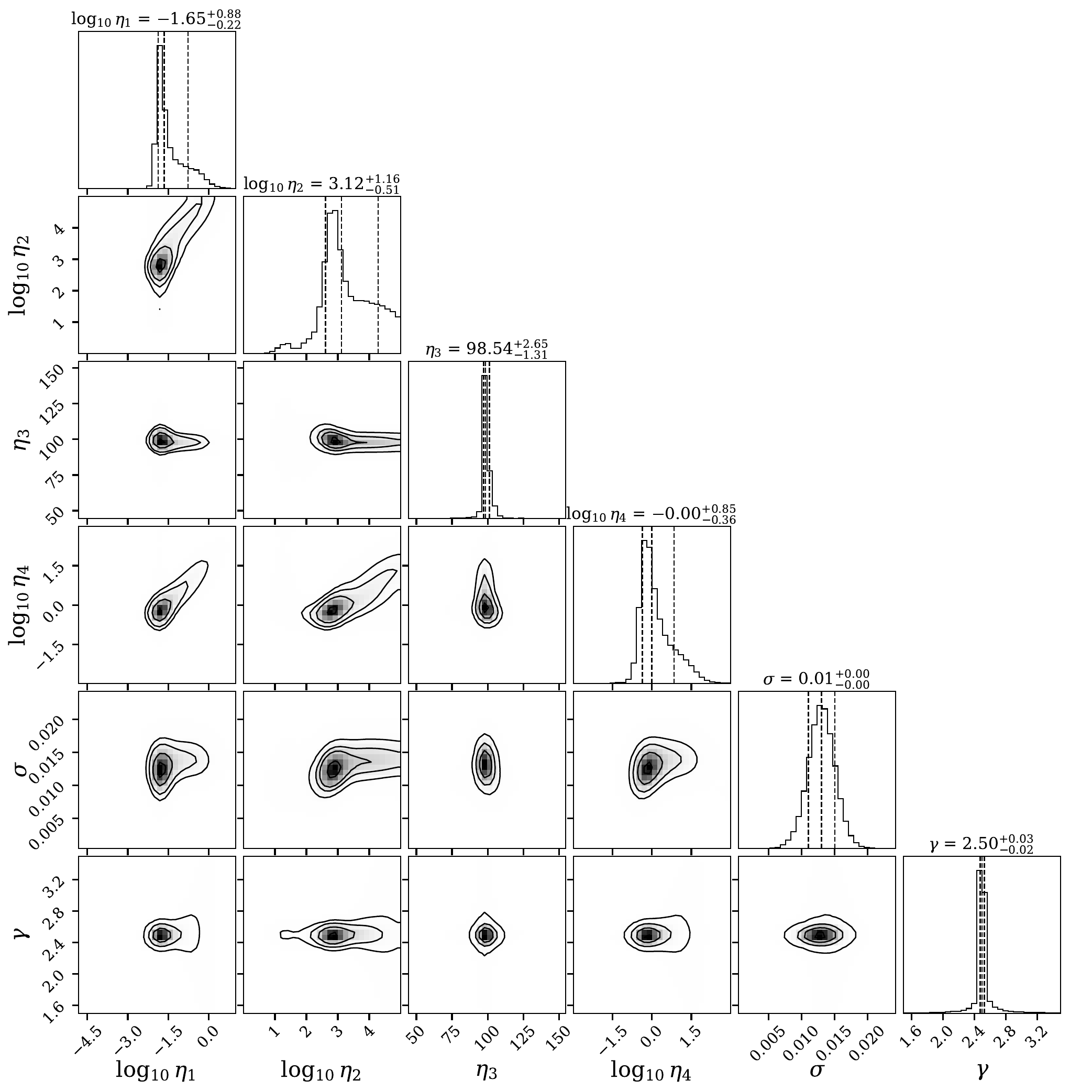}
    \end{tabular}
    \caption{Corner plots for Ross 128 (left) and GJ 1093 (right). Uncorrected data is used on top, and corrected data is used on bottom.}
    \label{fig:corner_Ross_128_GJ_1093}
\end{figure*}

Figures \ref{fig:corner_GJ_699_teegarden} and \ref{fig:corner_Ross_128_GJ_1093} show the GP posterior corner plots for GJ~699, Teegarden's Star, Ross~128, and GJ~1093, before and after the correction (as described in Sections \ref{sec:gj_699} through \ref{sec:gj_1093}).

\clearpage

\section{EW Plots for Additional Stars}
Figures \ref{fig:gj_725_a}, \ref{fig:gj_411}, and \ref{fig:ad_leo} show the EW time series and associated GLS periodograms for GJ~725~A, GJ~411, and AD~Leo, as described in Section~\ref{sec:other_targets}.

\renewcommand{\thefigure}{B\arabic{figure}}
\setcounter{figure}{0}
\renewcommand{\thetable}{B\arabic{table}}
\setcounter{table}{0}

\begin{figure}[htbp]
    \centering
    \includegraphics[width=\textwidth]{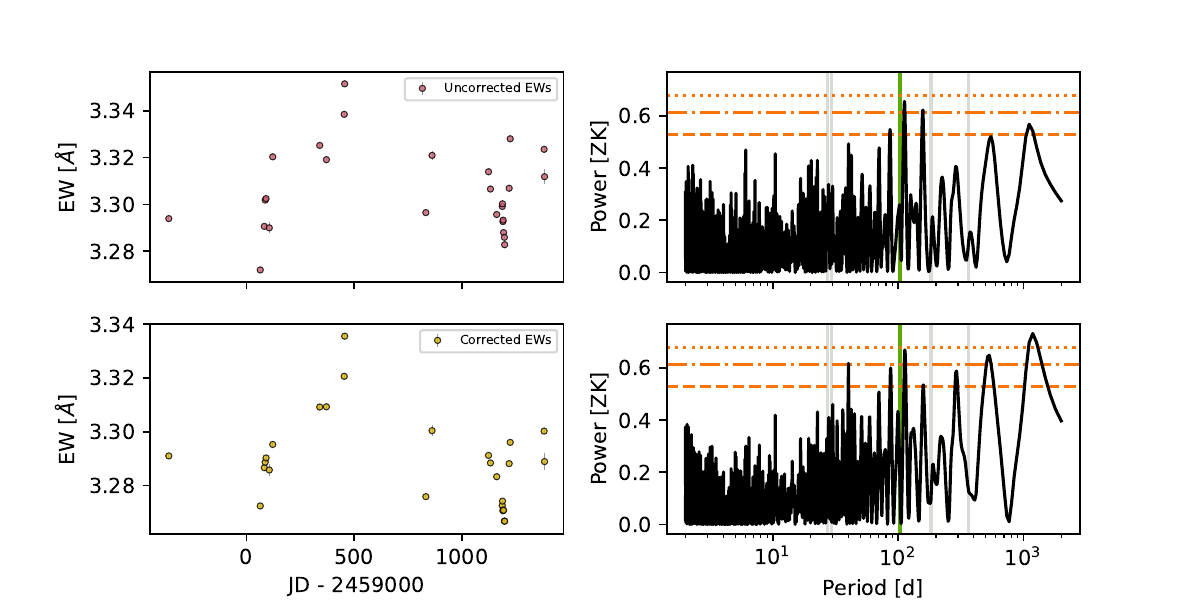}
    \caption{Summed equivalent width time series (left) and GLS periodogram (right) for GJ 725 A. The literature rotation period is indicated in green, and systematic yearly and lunar periods are indicated in gray.
    \label{fig:gj_725_a}}
\end{figure}

\begin{figure}[htbp]
    \centering
    \includegraphics[width=\textwidth]{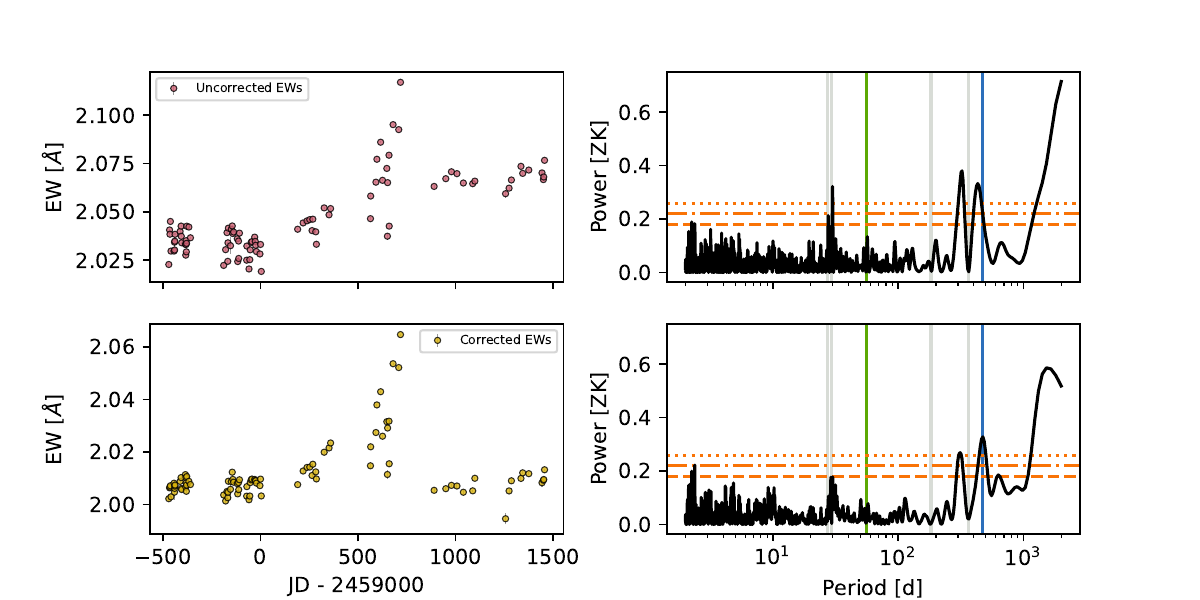}
    \caption{Same as in Figure~\ref{fig:gj_725_a}, but for GJ 411. The blue line indicates another literature rotation period for GJ 411.
    \label{fig:gj_411}}
\end{figure}

\begin{figure}[htbp]
    \centering
    \includegraphics[width=\textwidth]{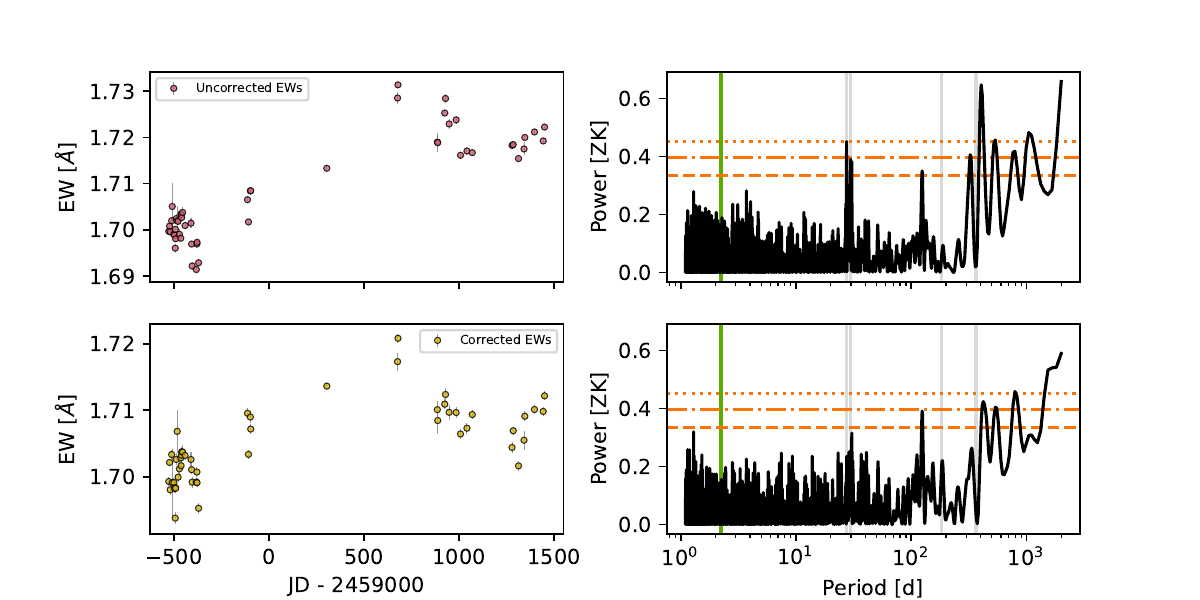}
    \caption{Same as in Figure~\ref{fig:gj_725_a} but for AD Leo.}
    \label{fig:ad_leo}
\end{figure}

\end{document}